\documentclass[aps,prl,twocolumn,superscriptaddress,nofootinbib,longbibliography]{revtex4-2}

\usepackage{amsmath,amssymb,amsfonts}
\usepackage{bm}
\usepackage{graphicx}
\usepackage{booktabs}
\usepackage{xcolor}
\usepackage{tikz}
\usetikzlibrary{positioning,calc}
\usepackage[colorlinks=true,linkcolor=blue!60!black,citecolor=blue!60!black,urlcolor=blue!60!black]{hyperref}

\newtheorem{theorem}{Theorem}
\newtheorem{lemma}{Lemma}

\newenvironment{proof}[1][Proof]{\par\noindent\textit{#1.}\ }{\hfill$\square$\par}

\newtheorem{stheorem}{Theorem}

\newtheorem{slemma}[stheorem]{Lemma}
\newtheorem{sproposition}[stheorem]{Proposition}
\newtheorem{scorollary}[stheorem]{Corollary}
\newtheorem{sremark}[stheorem]{Remark}

\newcommand{\ket}[1]{|#1\rangle}

\newcommand{\mH}{\mathcal{H}}
\newcommand{\cone}{\operatorname{cone}}
\newcommand{\id}{\mbox{\normalfont\openone}}

\newcommand{\Om}{\Omega_{\mathrm{Q}}}

\begin{document}

\title{Outerplanarity decides all-versus-nothing proofs of contextuality}

\author{Tahmeed Hossain}
\affiliation{Department of Theoretical Physics, University of Dhaka, Dhaka 1000, Bangladesh}

\date{\today}

\begin{abstract}
Record the contexts of a set of $\pm1$-valued observables, each lying in exactly two contexts, as the vertices of a multigraph $H$ and the observables as its edges. Arkhipov showed that a state-independent parity proof of contextuality exists if and only if $H$ is non-planar, the minimal cases being the Peres--Mermin square ($K_{3,3}$) and Mermin's pentagram ($K_5$). We prove the state-dependent counterpart: a Greenberger--Horne--Zeilinger-type (all-versus-nothing) proof exists if and only if $H$ is not outerplanar, the minimal cases being Mermin's form of the GHZ argument ($K_4$) and Peres' singlet argument ($K_{2,3}$). Necessity is an operator identity: for outerplanar $H$ the context products, multiplied in the order of a one-page book embedding, equal the identity in every realization, including commuting-operator ones. Consequently the parity witness of $n$ contexts is bounded by the chained-Bell value $n\cos(\pi/n)$ in every state, with equality when $n$ is even and $H$ has a Hamiltonian cycle. Sufficiency is constructive with Pauli operators on at most three qubits. The GHZ atom is rigid, as known from contextuality-based self-testing, and below dimension eight its witness drops in a staircase, $2\sqrt2$ for $4\le d\le7$ and the noncontextual value $2$ for $d\le3$; the Peres atom needs dimension four. A cone duality links the two theorems: adjoining the context products as one further context turns an all-versus-nothing proof into a state-independent one (GHZ $\mapsto$ pentagram, Peres $\mapsto$ square), and deleting any context of a state-independent proof leaves an all-versus-nothing one. This gives a hierarchy with forbidden minors: the excess of the quantum over the noncontextual value is minor-monotone, positive iff $H$ has a $C_4$ minor (CHSH), maximal iff $H$ has a $K_4$ or $K_{2,3}$ minor, and maximal in every state of some realization iff $H$ has a $K_5$ or $K_{3,3}$ minor.
\end{abstract}

\maketitle

\emph{Introduction.}---Parity proofs are the simplest proofs of quantum contextuality~\cite{Kochen1967,Bell1966,Peres1990,Mermin1990PRL,Peres1991,Mermin1993,Budroni2022}. One takes $\pm1$-valued observables, groups them into contexts of mutually compatible observables so that every observable lies in exactly two contexts, and compares the quantum predictions for the context products with noncontextual value assignments: since every value enters twice in the product of all context products, that product is $+1$ classically, whereas quantum theory can make it $-1$. The Peres--Mermin square and Mermin's pentagram~\cite{Mermin1990PRL,Peres1991} are \emph{state-independent}: every context product is $\pm\id$ as an operator. The Greenberger--Horne--Zeilinger (GHZ) argument~\cite{GHZ1989,GHSZ1990,Mermin1990PT} and Peres' two-qubit singlet argument~\cite{Peres1990} are \emph{state-dependent}: the context products are sharp only in a particular state. Both are ``all-versus-nothing'' (AvN) arguments~\cite{AbramskyBrandenburger2011,Abramsky2017} and resources for measurement-based and fault-tolerant quantum computation~\cite{Raussendorf2013,Howard2014}.

Which arrangements of contexts support such proofs? Record the contexts as the vertices and the observables as the edges of a multigraph $H$ (an edge joins the two contexts containing the observable). For the state-independent case the answer is a theorem of Arkhipov~\cite{Arkhipov2012}: $H$ admits a state-independent parity proof if and only if $H$ is non-planar~\cite{Paddock2023,CleveMittal2014,OkayRaussendorf2020}. By Kuratowski's theorem the minimal arrangements are $K_{3,3}$, the square, and $K_5$, the pentagram. For the state-dependent case no such characterization is known. The results closest to it determine which \emph{stabilizer states} admit an AvN argument~\cite{Abramsky2017,KimAbramsky2023}, a question about states rather than arrangements, and which \emph{compatibility graphs} admit contextuality of any kind~\cite{XuCabello2019}.

\begin{figure*}[t]
\centering
\begin{tikzpicture}[
  ctx/.style={circle,draw,fill=black!5,inner sep=1pt,minimum size=7mm,font=\scriptsize},
  apex/.style={circle,draw,dashed,inner sep=1pt,minimum size=7mm,font=\small},
  lab/.style={font=\scriptsize,fill=white,inner sep=1pt},
  captn/.style={font=\footnotesize}]
\node[ctx] (c1) at (0,0) {$c_1$};
\node[ctx] (c2) at (2.4,0) {$c_2$};
\node[ctx] (c3) at (2.4,2.4) {$c_3$};
\node[ctx] (c4) at (0,2.4) {$c_4$};
\draw (c1)--(c2) node[lab,midway]{$B_1$};
\draw (c2)--(c3) node[lab,midway]{$A_2$};
\draw (c3)--(c4) node[lab,midway]{$B_2$};
\draw (c4)--(c1) node[lab,midway]{$A_1$};
\node[captn] at (1.2,-0.9) {(a) $C_4$: CHSH};
\node[ctx] (v1) at (6.1,2.9) {$XYY$};
\node[ctx] (v2) at (4.4,0) {$YXY$};
\node[ctx] (v3) at (7.8,0) {$YYX$};
\node[ctx] (v0) at (6.1,1.0) {$XXX$};
\draw (v0)--(v1) node[lab,pos=0.5]{$X_1$};
\draw (v0)--(v2) node[lab,pos=0.5]{$X_2$};
\draw (v0)--(v3) node[lab,pos=0.5]{$X_3$};
\draw (v1)--(v2) node[lab,pos=0.5]{$Y_3$};
\draw (v1)--(v3) node[lab,pos=0.5]{$Y_2$};
\draw (v2)--(v3) node[lab,pos=0.5]{$Y_1$};
\node[apex] (a) at (9.5,1.5) {$\ast$};
\draw[dashed] (a)--(v1); \draw[dashed] (a)--(v2); \draw[dashed] (a)--(v3); \draw[dashed] (a) to[bend left=14] (v0);
\node[captn] at (6.6,-0.9) {(b) $K_4$: GHZ;\quad $K_4+\ast=K_5$: pentagram};
\node[ctx] (P) at (11.4,1.4) {$P$};
\node[ctx] (Q) at (15.6,1.4) {$Q$};
\node[ctx] (R1) at (13.5,2.9) {$R_1$};
\node[ctx] (R2) at (13.5,1.4) {$R_2$};
\node[ctx] (R3) at (13.5,-0.1) {$R_3$};
\draw (P)--(R1) node[lab,pos=0.5]{$X_1$};
\draw (P)--(R2) node[lab,pos=0.5]{$Y_2$};
\draw (P)--(R3) node[lab,pos=0.5]{$X_1Y_2$};
\draw (Q)--(R1) node[lab,pos=0.5]{$X_2$};
\draw (Q)--(R2) node[lab,pos=0.5]{$Y_1$};
\draw (Q)--(R3) node[lab,pos=0.5]{$Y_1X_2$};
\node[apex] (b) at (17.0,-0.1) {$\ast$};
\draw[dashed] (b) to[bend right=18] (R1);
\draw[dashed] (b) to[bend right=8] (R2);
\draw[dashed] (b)--(R3);
\draw[dotted,thick] (b) to[bend left=20] (Q);
\draw[dotted,thick] (b) to[bend left=38] (P);
\node[captn] at (14.3,-0.9) {(c) $K_{2,3}$: Peres;\quad $K_{2,3}+\ast\supseteq K_{3,3}$: square};
\end{tikzpicture}
\caption{The forbidden minors of the levels of Theorem~\ref{thm:trichotomy}. Vertices are contexts, edges are observables; $X_j,Y_j,Z_j$ act on qubit $j$. (a)~$C_4$, contexts $\{A_1,B_1\},\{B_1,A_2\},\{A_2,B_2\},\{B_2,A_1\}$: CHSH. (b)~$K_4$, contexts $XXX,XYY,YXY,YYX$: the GHZ argument, with $\ket{\mathrm{GHZ}}$ a joint eigenvector of eigenvalues $(+,-,-,-)$. (c)~$K_{2,3}$ with Peres' six observables: $S_P=S_Q=\id$, $S_{R_1}=X_1X_2$, $S_{R_2}=Y_1Y_2$, $S_{R_3}=Z_1Z_2$, all $-1$ on the singlet. The dashed apex context $\ast$ consists of the $S_v$ (Theorem~\ref{thm:cone}): it turns $K_4$ into $K_5$ with the pentagram observables, and $K_{2,3}$ into $K_{3,3}$ with the nine Peres--Mermin observables once the two dotted edges carrying $\id$ are removed.}
\label{fig:atoms}
\end{figure*}
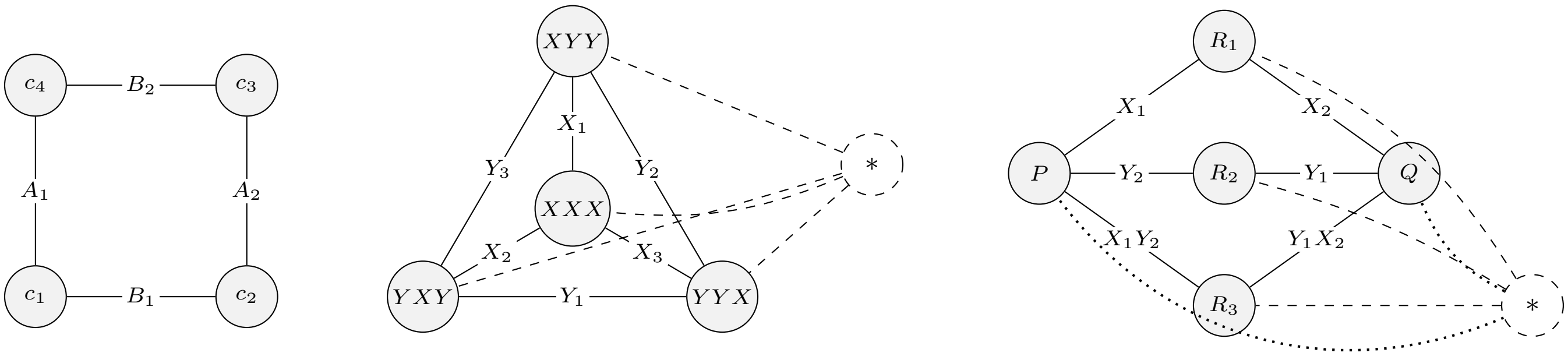

We prove that the state-dependent answer is outerplanarity. A graph is outerplanar if it can be drawn in the plane with all vertices on the outer face; equivalently~\cite{ChartrandHarary1967,Syslo1979}, if it contains no subdivision of $K_4$ or of $K_{2,3}$; equivalently~\cite{BernhartKainen1979}, if its vertices can be placed on a line so that all edges, drawn as arcs in the upper half-plane, are pairwise non-crossing (a one-page book embedding). Our main results are:
(i)~if $H$ is outerplanar, the context products multiplied in the order of a book embedding equal the identity operator for every realization, so no state can be an AvN state (Theorem~\ref{thm:identity}), and the parity witness stays below $n\cos(\pi/n)$, with equality when $n$ is even and $H$ is Hamiltonian (Theorem~\ref{thm:angle});
(ii)~if $H$ is not outerplanar, an AvN proof exists with Pauli operators on at most three qubits (Theorem~\ref{thm:existence}); the minimal arrangements are $K_4$, which is Mermin's form of the GHZ argument, and $K_{2,3}$, which is Peres' singlet argument; the $K_4$ atom is rigid and needs dimension eight, as known from contextuality-based self-testing~\cite{Santos2022}, its witness obeys a dimension staircase (Theorem~\ref{thm:rigid}), and the $K_{2,3}$ atom needs dimension four;
(iii)~AvN proofs of $H$ correspond to state-independent proofs of the cone of $H$, the apex context being the set of context products (Theorem~\ref{thm:cone}); this sends the GHZ argument to the pentagram and Peres' argument to the square, and it recovers Arkhipov's theorem for graphs with a dominating vertex;
(iv)~a hierarchy of arrangements with forbidden minors and a minor-monotone excess (Theorem~\ref{thm:trichotomy}), whose forbidden minors are the canonical examples CHSH, GHZ/Peres and pentagram/square (Fig.~\ref{fig:atoms}).
Every claim that admits a finite check---the atomic arguments, the cone constructions, the identity of Theorem~\ref{thm:identity} and the bound of Theorem~\ref{thm:angle} on random realizations, the lifting along minors, the prism realization, the exclusivity-graph invariants, the dimension staircase, and the classification of all 1253 graphs with at most seven vertices---is verified by a short script in the Supplemental Material (SM)~\cite{SM}.

\emph{Setting.}---An \emph{arrangement} is a finite loopless multigraph $H=(V,E)$; we write $n=|V|$ and $e\ni v$ if $v$ is an endpoint of $e$. A \emph{realization} of $H$ on a Hilbert space $\mH$ is a family $(A_e)_{e\in E}$ of Hermitian involutions, $A_e=A_e^\dagger=A_e^{-1}$, such that $A_eA_f=A_fA_e$ whenever $e$ and $f$ share a vertex. The \emph{context products} are $S_v=\prod_{e\ni v}A_e$ ($S_v=\id$ if $v$ is isolated); each $S_v$ is a Hermitian involution. A realization is a \emph{Kochen--Specker (KS) proof} if $S_v=\epsilon_v\id$ for all $v$ with $\prod_v\epsilon_v=-1$. It is an \emph{AvN proof} if there is a unit vector $\psi\in\mH$ with
\begin{equation}
S_v\psi=\epsilon_v\psi\quad(v\in V),\qquad \prod_{v\in V}\epsilon_v=-1 .
\label{eq:avn}
\end{equation}
No commutation among the $S_v$ is assumed. Every KS proof is an AvN proof. Both contradict noncontextual assignments $a\colon E\to\{\pm1\}$, since $\prod_v\prod_{e\ni v}a_e=\prod_e a_e^2=1$. Equivalently, with
\begin{equation}
\chi_\epsilon=\sum_{v\in V}\epsilon_vS_v,\qquad \prod_v\epsilon_v=-1,
\label{eq:witness}
\end{equation}
every noncontextual assignment gives $\langle\chi_\epsilon\rangle\le n-2$ (an odd number of contexts miss their sign). Since $\epsilon_vS_v\le\id$, $\langle\psi|\chi_\epsilon|\psi\rangle=n$ iff $\psi$ is an AvN state with eigenvalues $\epsilon$, and $\chi_\epsilon=n\id$ iff the realization is a KS proof. The compatibility graph of the observables is the line graph $L(H)$. KS proofs in this sense are Arkhipov's magic arrangements~\cite{Arkhipov2012}, with the same general operators; the Paulis below are a convenience, not a restriction.

\emph{Outerplanar arrangements.}---Fix a one-page book embedding of $H$, i.e.\ an ordering $v_1<\dots<v_n$ of $V$ such that no two edges $v_iv_j$ and $v_kv_l$ satisfy $i<k<j<l$. By the theorem of Bernhart and Kainen~\cite{BernhartKainen1979}, $H$ has one iff it is outerplanar; parallel edges do not affect this.

\begin{theorem}\label{thm:identity}
If $v_1<\dots<v_n$ is a one-page book embedding of $H$, then for every realization of $H$ on every Hilbert space
\begin{equation}
S_{v_1}S_{v_2}\cdots S_{v_n}=\id .
\label{eq:identity}
\end{equation}
In particular an outerplanar arrangement admits no AvN proof.
\end{theorem}

\begin{proof}
Induction on $|E|$; the case $E=\emptyset$ is trivial. Pick an edge $e=v_iv_j$, $i<j$, of minimal span $j-i$, and let $E_0$ be the set of edges parallel to $e$ (including $e$). An edge $f\notin E_0$ with an endpoint $v_k$, $i<k<j$, would either lie inside $[i,j]$ and have smaller span than $e$, or cross $e$; both are excluded. Hence $v_{i+1},\dots,v_{j-1}$ are isolated and $S_{v_k}=\id$ for $i<k<j$. Let $P=\prod_{f\in E_0}A_f$; the factors commute (they share both endpoints), so $P$ is well defined and $P^2=\id$. Since the factors of $S_{v_i}$ commute, $S_{v_i}=S'_{v_i}P$ and $S_{v_j}=PS'_{v_j}$, where $S'$ denotes the context products of $H'=H-E_0$ (the same realization restricted). Therefore
\[
S_{v_i}S_{v_{i+1}}\cdots S_{v_j}=S'_{v_i}P\,\id\cdots\id\,PS'_{v_j}=S'_{v_i}S'_{v_{i+1}}\cdots S'_{v_j},
\]
and $S_v=S'_v$ for all other $v$. The ordering is a book embedding of $H'$, so the induction hypothesis gives $S'_{v_1}\cdots S'_{v_n}=\id$. If $\psi$ satisfied Eq.~\eqref{eq:avn}, applying Eq.~\eqref{eq:identity} to $\psi$ would give $\psi=(\prod_v\epsilon_v)\psi=-\psi$.
\end{proof}

The proof uses only $A_e^2=\id$ and the commutation of observables sharing a context, i.e.\ Eq.~\eqref{eq:identity} is an identity in the group $W(H)$ generated by the symbols $a_e$ subject to $a_e^2=1$ and $a_ea_f=a_fa_e$ for adjacent edges (the right-angled Coxeter group of $L(H)$; cf.\ the solution groups of~\cite{CleveMittal2014,CleveLiuSlofstra2017,Paddock2023}). It therefore holds for every unital representation, in particular for commuting-operator realizations in infinite dimensions, such as inside the local algebras of a quantum field theory. Conversely, if $H$ is not outerplanar then no ordering of the context words $s_v=\prod_{e\ni v}a_e$ multiplies to $1$ in $W(H)$, because the Pauli realization of Theorem~\ref{thm:existence} below maps every such product to $-\id$ (Lemma~\ref{lem:pauli}); outerplanarity is decided by a word problem in $W(H)$. The vertex order matters: for a path $u\!-\!v\!-\!w\!-\!x$ the order $(u,w,v,x)$ gives $A_1A_2A_3A_1A_2A_3\neq\id$ when $A_1$ and $A_3$ do not commute.

The identity also bounds approximate AvN behavior, and the bound is the chained-Bell value.

\begin{theorem}\label{thm:angle}
If $H$ is outerplanar with $n\ge2$ contexts, then for every realization, every state and every $\epsilon$ with $\prod_v\epsilon_v=-1$,
\begin{equation}
\langle\chi_\epsilon\rangle\le n\cos\frac{\pi}{n}=n-2n\sin^2\frac{\pi}{2n}\le n-\frac{2}{n}.
\label{eq:angle}
\end{equation}
The bound is attained if $n$ is even and $H$ has a Hamiltonian cycle.
\end{theorem}

\begin{proof}
It suffices to treat a unit vector $\psi$. Let $Q_k=\epsilon_{v_k}S_{v_k}$ along a book embedding, so $Q_1\cdots Q_n=-\id$ by Eq.~\eqref{eq:identity}. On unit vectors, $d(x,y)=\arccos\operatorname{Re}\langle x|y\rangle$ is the geodesic distance of the real unit sphere of $\mH$ (with the real inner product $\operatorname{Re}\langle\cdot|\cdot\rangle$), hence a metric, and it is invariant under unitaries. Put $\psi_k=Q_1\cdots Q_k\psi$, so $\psi_0=\psi$, $\psi_n=-\psi$ and $d(\psi_0,\psi_n)=\pi$. Since $\psi_{k-1}=U\psi$ and $\psi_k=UQ_k\psi$ with $U=Q_1\cdots Q_{k-1}$, the triangle inequality and invariance give $\pi\le\sum_kd(\psi_{k-1},\psi_k)=\sum_kd(\psi,Q_k\psi)=\sum_k\theta_k$ with $\cos\theta_k=\langle\psi|Q_k|\psi\rangle$ and $\theta_k\in[0,\pi]$. So $\langle\chi_\epsilon\rangle=\sum_k\cos\theta_k$ with $\sum_k\theta_k\ge\pi$. Lowering angles raises cosines, so we may assume $\sum_k\theta_k=\pi$; then at most one angle, say $\theta_1$, exceeds $\pi/2$. If none does, Jensen's inequality for $\cos$, which is concave on $[0,\pi/2]$, gives $\sum_k\cos\theta_k\le n\cos(\pi/n)$. Otherwise put $t=\pi-\theta_1<\pi/2$; Jensen's inequality for the other $n-1$ angles gives $\sum_k\cos\theta_k\le h(t)=(n-1)\cos\frac{t}{n-1}-\cos t$, which is nondecreasing on $[0,\pi/2]$ because $\sin\frac{t}{n-1}\le\sin t$ there, and $h(\pi/2)$ is the first-case value at the angles $(\frac\pi2,\frac{\pi}{2n-2},\dots,\frac{\pi}{2n-2})$, hence at most $n\cos(\pi/n)$. (Jensen's inequality on all of $[0,\pi]$ is not available: $\cos$ is not concave there.) The last step in Eq.~\eqref{eq:angle} uses $\sin x\ge2x/\pi$ on $[0,\pi/2]$. For attainment, number the edges of a Hamiltonian cycle $e_0,\dots,e_{n-1}$ in cyclic order, let $A_{e_k}=\cos\frac{k\pi}{n}Z+\sin\frac{k\pi}{n}X$ act on qubit~1 for even $k$ and on qubit~2 for odd $k$, and put $A_e=\id$ on all other edges. Consecutive cycle edges act on different qubits ($n$ even is needed for the pair $e_{n-1},e_0$), so this is a realization. In $\ket{\Phi^+}=(\ket{00}+\ket{11})/\sqrt2$ the context of $e_{k-1},e_k$ has $\langle S\rangle=\cos\frac\pi n$ for $1\le k\le n-1$, and the context of $e_{n-1},e_0$ has $\cos\frac{(n-1)\pi}{n}=-\cos\frac\pi n$; with $\epsilon=-1$ on the latter, $\langle\chi_\epsilon\rangle=n\cos\frac\pi n$.
\end{proof}

For $C_n$ with $n$ even, Eq.~\eqref{eq:angle} is the maximal quantum value of the chained Bell expression: Braunstein and Caves introduced the inequality and the settings used above~\cite{BraunsteinCaves1990}, and Wehner proved that no quantum strategy does better~\cite{Wehner2006}; the $n$-cycle scenario is solved in general in~\cite{Araujo2013}. For odd $n$ the cycle does not attain the bound (for $C_5$ the maximum is $3.944<5\cos(\pi/5)\approx4.045$~\cite{KCBS2008,Araujo2013}). Theorem~\ref{thm:angle} shows that the chained-Bell value bounds \emph{every} outerplanar arrangement with $n$ contexts, whatever its chords, with a dimension-independent gap $2n\sin^2(\pi/2n)\ge2/n$ below the AvN value; the proof uses no tensor-product structure and no commutation beyond the contexts. With Pauli observables the cycles behave differently: for $n>4$ no realization of the $n$-cycle by Pauli observables in which only observables sharing a context commute is contextual, whereas every such realization of $C_4$ reaches $2\sqrt2$~\cite{ChoudharyBarbosa2025}. So for $n\ge5$ a Pauli realization of $C_n$ exceeds $n-2$ only through additional commutations, as in the lifted realizations of Lemma~\ref{lem:lift}, whereas Pauli operators suffice for every AvN proof (Theorem~\ref{thm:existence} below). Without a Hamiltonian cycle the bound need not be attained: for two squares sharing one context ($n=7$), giving the two squares chained-Bell observables of one hexagon, with the two operators at the shared context repeated, yields $1+3\sqrt3\approx6.196$, below $7\cos(\pi/7)\approx6.307$, and moment-matrix upper bounds match this value numerically~\cite{SM}.

\emph{Non-outerplanar arrangements.}---We use Pauli operators $X_j,Y_j,Z_j$ of qubit $j$ and write $\ket{\mathrm{GHZ}}=(\ket{000}+\ket{111})/\sqrt2$, $\ket{\psi^-}=(\ket{01}-\ket{10})/\sqrt2$.

\begin{lemma}\label{lem:atoms}
(a)~$K_4$ with contexts $XXX$, $XYY$, $YXY$, $YYX$ and the six single-qubit observables as edges [Fig.~\ref{fig:atoms}(b)] is an AvN proof with $\psi=\ket{\mathrm{GHZ}}$; moreover $S_{XXX}S_{XYY}S_{YXY}S_{YYX}=-\id$.
(b)~$K_{2,3}$ with contexts $P=\{X_1,Y_2,X_1Y_2\}$, $Q=\{Y_1,X_2,Y_1X_2\}$, $R_1=\{X_1,X_2\}$, $R_2=\{Y_2,Y_1\}$, $R_3=\{X_1Y_2,Y_1X_2\}$ [Fig.~\ref{fig:atoms}(c)] is an AvN proof with $\psi=\ket{\psi^-}$; moreover $S_PS_QS_{R_1}S_{R_2}S_{R_3}=-\id$.
Neither is a KS proof.
\end{lemma}

\begin{proof}
(a)~The context products are the Pauli strings $XXX,XYY,YXY,YYX$; their product is $(X X Y Y)\otimes(XYXY)\otimes(XYYX)=\id\otimes(-\id)\otimes\id=-\id$, and $\ket{\mathrm{GHZ}}$ has eigenvalues $(+1,-1,-1,-1)$. (b)~$S_P=X_1Y_2\cdot X_1Y_2=\id$, $S_Q=\id$, $S_{R_1}=X_1X_2$, $S_{R_2}=Y_1Y_2$, $S_{R_3}=X_1Y_2Y_1X_2=Z_1Z_2$, whose product is $(XYZ)\otimes(XYZ)=(i)(i)\id=-\id$; the singlet has eigenvalue $-1$ for $X_1X_2$, $Y_1Y_2$, $Z_1Z_2$. Commutation within contexts is immediate ($X_1Y_2$ and $Y_1X_2$ commute because they anticommute on each qubit). Not all $S_v$ are scalars.
\end{proof}

Part (b) is the six-observable singlet argument of Peres~\cite{Peres1990} in the form in which it is a sub-arrangement of the square: Peres' argument uses six of the nine square observables and the singlet, and Mermin obtained the state-independent square by adjoining the remaining three~\cite{Mermin1990PRL,Mermin1993}. (Which six Peres chose is immaterial: by Theorem~\ref{thm:cone}(a) below, deleting \emph{any} context of the square leaves an AvN proof on $K_{2,3}$ plus two trivial edges~\cite{SM}.) A local Clifford unitary (on qubit~1 the cyclic map $X\mapsto Z\mapsto Y\mapsto X$, on qubit~2 the quarter turn $Y\mapsto Z\mapsto-Y$ about the $x$ axis) carries (b) to the arrangement with contexts $\{Z_1,Z_2,Z_1Z_2\}$, $\{X_1,X_2,X_1X_2\}$, $\{Z_1,X_2\}$, $\{X_1,Z_2\}$, $\{Z_1Z_2,X_1X_2\}$, and the singlet to $Z_1Z_2\ket{C}$, where $\ket{C}$ is the two-qubit cluster state~\cite{Briegel2001} stabilized by $Z_1X_2$ and $X_1Z_2$; $\ket{C}$ itself is an AvN state of this cluster-state form, and in both forms the witness has spectrum $(5,1,1,1)$. Part (a) is Mermin's four-context version of the GHZ argument~\cite{Mermin1990PT}. Realizations lift along graph minors (deleting edges and vertices, contracting edges).

\begin{lemma}\label{lem:lift}
Let $K$ be a minor of $H$. Every realization of $K$ lifts to a realization of $H$ on the same space such that, for every state, $\langle\chi_\epsilon\rangle-(n-2)$ is unchanged (with $\epsilon_v=+1$ on the new contexts), joint eigenvectors of the context products remain joint eigenvectors with the same eigenvalue product, and KS proofs remain KS proofs. Moreover, edges carrying $\pm\id$ may be deleted or added freely in AvN and KS proofs.
\end{lemma}

\begin{proof}
A deleted edge gets $A_e=\id$; a deleted vertex returns with $S_v=\id$. If $K=H/e$ with $e=uv$ contracted to $w$ (parallel copies of $e$ deleted first), keep the other operators and put $A_e=\prod_{f\ni u,f\neq e}A_f$: these $A_f$ lie in the context $w$ of $K$, so $A_e$ is a Hermitian involution commuting with every edge at $u$ and at $v$; then $S_u=A_e^2=\id$ and $S_v$ is the context product of $K$ at $w$. In each step the witness value and $n$ grow by the same amount. An edge with $A_e=c\id$ multiplies $\epsilon_u\epsilon_v$ by $c^2=1$.
\end{proof}

Subdividing an edge is a contraction read backwards: both halves carry the old operator.

\begin{theorem}\label{thm:existence}
If $H$ is not outerplanar, then $H$ admits an AvN proof by Pauli operators on three qubits; two qubits suffice if $H$ has a $K_{2,3}$ minor.
\end{theorem}

\begin{proof}
By Chartrand and Harary~\cite{ChartrandHarary1967}, a non-outerplanar graph has $K_4$ or $K_{2,3}$ as a minor (equivalently, contains a subdivision of one; parallel edges are irrelevant). Apply Lemma~\ref{lem:atoms} to the atom and Lemma~\ref{lem:lift}.
\end{proof}

Theorems~\ref{thm:identity} and~\ref{thm:existence} show that the existence of an AvN proof does not depend on the class of Hilbert spaces admitted: if any realization, finite- or infinite-dimensional, admits an AvN state, then a three-qubit Pauli realization does---the state-dependent analogue of the coincidence of quantum and commuting-operator perfect strategies for Arkhipov's games~\cite{Paddock2023}, in contrast to general linear-system games~\cite{Slofstra2020,Slofstra2019}.

\emph{Cone duality.}---Let $\cone(H)$ be $H$ with one new vertex $\ast$ joined to every $v\in V$ by one edge.

\begin{lemma}\label{lem:pauli}
In an AvN proof by signed Pauli strings the $S_v$ pairwise commute and $\prod_{v}S_v=-\id$.
\end{lemma}

\begin{proof}
Pauli strings commute or anticommute, and anticommuting involutions have no common eigenvector; every edge string enters $\prod_vS_v$ twice, so $\prod_vS_v=c\id$ with $c=\pm1$, and Eq.~\eqref{eq:avn} gives $c=-1$.
\end{proof}

\begin{theorem}\label{thm:cone}
$H$ admits an AvN proof if and only if $\cone(H)$ admits a KS proof. Explicitly: (a)~if $(A_e)$ is a KS proof of an arrangement $G$ and $\ast\in V(G)$, then $(A_e)_{e\not\ni\ast}$ is an AvN proof of $G-\ast$; (b)~if $(A_e,\psi)$ is an AvN proof of $H$ in which the $S_v$ pairwise commute and $\prod_vS_v=-\id$---by Lemma~\ref{lem:pauli}, any AvN proof by Pauli operators---then assigning $S_v$ to the apex edge $\ast v$ gives a KS proof of $\cone(H)$ on the same space.
\end{theorem}

\begin{proof}
(a)~Let $B_v$ be the product of the observables on the edges joining $\ast$ and $v$ ($B_v=\id$ if there are none). The context products of $G-\ast$ are $S'_v=\epsilon_vB_v$. The $B_v$ are commuting involutions with $\prod_vB_v=S_\ast=\epsilon_\ast\id$, so their joint spectral projections $\prod_v\frac12(\id+\delta_vB_v)$, $\delta\in\{\pm1\}^{V(G)\setminus\ast}$, sum to $\id$ and one of them is nonzero; a unit vector $\psi$ in its range satisfies $S'_v\psi=\epsilon_v\delta_v\psi$ with $\prod_v\epsilon_v\delta_v=\epsilon_\ast\prod_{v\neq\ast}\epsilon_v=-1$. (b)~$S_v$ commutes with every $A_e$, $e\ni v$, so the enlarged context at $v$ is commutative with product $S_v^2=\id$; the apex context $\{S_v\}$ is commutative with product $-\id$; the total sign is $-1$. The equivalence: (a) gives $\Leftarrow$; for $\Rightarrow$, an AvN proof of $H$ makes $H$ non-outerplanar (Theorem~\ref{thm:identity}), Theorem~\ref{thm:existence} provides a Pauli AvN proof, and (b) applies.
\end{proof}

The GHZ arrangement has $\cone(K_4)=K_5$ with apex context $\{XXX,XYY,YXY,YYX\}$: the ten observables and five contexts of Mermin's pentagram. Peres' arrangement has apex context $\{\id,\id,X_1X_2,Y_1Y_2,Z_1Z_2\}$; deleting the two trivial edges [Lemma~\ref{lem:lift}(c)] leaves $K_{3,3}$ with the nine observables of the Peres--Mermin square, the stabilizer context $\{X_1X_2,Y_1Y_2,Z_1Z_2\}$ being Mermin's third row. Conversely, deleting any one context of any KS proof leaves an AvN proof whose AvN states are the joint eigenstates of the deleted context's observables; these span the space, so a joint measurement of the deleted context prepares an AvN state from any input.

Three remarks. First, since $H$ is outerplanar iff $\cone(H)$ is planar~\cite{ChartrandHarary1967}, Theorems~\ref{thm:identity}--\ref{thm:cone} reprove Arkhipov's theorem for graphs with a dominating vertex without his planar-contraction argument. Second, Theorem~\ref{thm:identity} cannot be obtained from Arkhipov's theorem by passing to the cone, because the construction (b) requires $\prod_vS_v=-\id$ on the whole space: the direct sum of the GHZ realization of $K_4$ with the trivial realization $A_e=\id$ on $\mathbb{C}$ is an AvN proof of $K_4$ with $\prod_vS_v=\operatorname{diag}(-1,\dots,-1,+1)$, and its apex construction is not a KS proof. Theorem~\ref{thm:identity} is the operator-level statement that closes this gap. Third, Kim and Abramsky conjectured~\cite{KimAbramsky2023} that a set of Pauli observables whose measurement cover is contextual for some state is state-independently AvN in its \emph{partial closure} (the abelian partial group it generates), and Khu \emph{et al.} have since proved this~\cite{KhuEtAl2026}. For parity AvN proofs Theorem~\ref{thm:cone}(b) with Lemma~\ref{lem:pauli} makes the closure step explicit: the context products $S_v$ lie in the partial closure, and adjoining them as one further context already gives a KS proof on the same space.

\emph{Three levels.}---Let $\Om(H)=\sup\langle\chi_\epsilon\rangle$, the supremum over all $\epsilon$ with $\prod_v\epsilon_v=-1$, all realizations and all states, and let $\mathrm{Ex}(H)=\Om(H)-(n-2)$ be the excess over the noncontextual bound. Trivially $0\le\mathrm{Ex}(H)\le2$, and by Lemma~\ref{lem:lift} the excess is minor-monotone: $\mathrm{Ex}(K)\le\mathrm{Ex}(H)$ for every minor $K$ of $H$.

\begin{theorem}\label{thm:trichotomy}
For every arrangement $H$ with $n$ contexts exactly one of the following holds:
\begin{enumerate}
\item[(i)] every cycle of $H$ has length $\le3$, and $\Om(H)=n-2$;
\item[(ii)] $H$ is outerplanar with a cycle of length $\ge4$, and $n-4+2\sqrt2\le\Om(H)\le n\cos(\pi/n)$;
\item[(iii)] $H$ is planar but not outerplanar, and $\Om(H)=n$ is attained, but in every realization only on a proper subspace;
\item[(iv)] $H$ is not planar, and some realization has $\chi_\epsilon=n\id$, i.e.\ is a KS proof.
\end{enumerate}
\end{theorem}

\begin{proof}[Sketch; details in the SM]
(iv) is Arkhipov's theorem~\cite{Arkhipov2012}; its dimension-free form~\cite{Paddock2023} excludes KS proofs on planar $H$ in every dimension, which gives the proper-subspace clause of (iii), and the rest of (iii) is Theorems~\ref{thm:identity} and~\ref{thm:existence}. $L(H)$ is chordal iff $H$ has no cycle of length $\ge4$; if it is chordal, Vorob'ev's theorem~\cite{Vorobev1962} extends the quantum marginals on the cliques of $L(H)$ to a joint distribution, so $\Om(H)=n-2$. A cycle of length $\ge4$ contracts to $C_4$, so $\mathrm{Ex}(H)\ge\mathrm{Ex}(C_4)=2\sqrt2-2$ by the CHSH value~\cite{CHSH1969}. The upper bound in (ii) is Theorem~\ref{thm:angle}.
\end{proof}

Level (i) is the special case of the chordality criterion of Xu and Cabello~\cite{XuCabello2019} in which the compatibility graph is a line graph. The levels are cut out by forbidden minors: (i) is ``no $C_4$ minor'', (i)--(ii) is ``no $K_4$ or $K_{2,3}$ minor'' and (i)--(iii) is ``no $K_5$ or $K_{3,3}$ minor''~\cite{ChartrandHarary1967,Diestel2017}. The five forbidden minors carry CHSH~\cite{CHSH1969}, the GHZ and Peres arguments, the pentagram and the square (Fig.~\ref{fig:atoms}), and the corresponding proofs lift along minors (Lemma~\ref{lem:lift}). Of the $1044$ graphs on seven vertices, $96$, $181$, $545$ and $222$ lie in the four levels~\cite{SM}.

\emph{Rigidity of the GHZ atom.}---Every non-outerplanar multigraph has at least six edges and four vertices, and $K_4$ is the only one with six edges on four vertices; hence an AvN proof needs at least six observables and four contexts, and the GHZ arrangement is the unique minimal one in both respects, while Peres' arrangement uses the same number of observables with five contexts and only two qubits. The price of the GHZ arrangement is dimension, and this is a theorem, not a search result. Label the edges of $K_4$ so that the three pairs of opposite (non-adjacent) edges are $(A,A')$, $(B,B')$, $(C,C')$; the contexts are $S_0=ABC$, $S_1=AB'C'$, $S_2=A'BC'$, $S_3=A'B'C$, and only opposite edges may fail to commute. The compatibility graph $L(K_4)$ is the octahedron $K_{2,2,2}$: this arrangement is the tripartite Bell scenario with two observables per party, in commuting-operator form, and for $\epsilon=(+,-,-,-)$ the witness $\chi_\epsilon$ is Mermin's operator.

\begin{theorem}\label{thm:rigid}
Let $(A_e,\psi)$ be an AvN proof of $K_4$ on any Hilbert space $\mH$. Then (a)~$\{A,A'\}\psi=\{B,B'\}\psi=\{C,C'\}\psi=0$; (b)~the closed subspace $\mH_0=\ker\{A,A'\}\cap\ker\{B,B'\}\cap\ker\{C,C'\}$ contains $\psi$, is invariant under the six observables, and is a unital module over $M_2\otimes M_2\otimes M_2$, so $\mH_0\cong\mathbb{C}^8\otimes\mathcal{K}$ and $\dim\mH\ge8$; (c)~on $\mH_0$ a unitary of the form $U_1\otimes U_2\otimes U_3\otimes\id_{\mathcal K}$ maps the six observables to $X_j\otimes\id$, $Y_j\otimes\id$ up to signs, and $\psi=\ket{\mathrm{GHZ}}\otimes\varphi$ in this frame. Moreover, (d)~on $\mathbb{C}^d$ the largest value of $\langle\chi_\epsilon\rangle$ over realizations of $K_4$, states and signs is $2$ for $d\le3$, $2\sqrt2$ for $4\le d\le7$ and $4$ for $d\ge8$.
\end{theorem}

\begin{proof}[Sketch; full proof in the SM]
(a)~Within-context commutation alone gives $S_0S_3=AA'BB'$ and $S_1S_2=AA'B'B$; on $\psi$ these equal $\epsilon_0\epsilon_3$ and $\epsilon_1\epsilon_2=-\epsilon_0\epsilon_3$, so adding and cancelling the invertible $AA'$ yields $\{B,B'\}\psi=0$, and symmetrically for the other pairs. (b)~Each anticommutator commutes with all six observables, so its kernel is invariant; on $\mH_0$ the three anticommuting pairs generate commuting unital copies of $M_2$, hence a faithful unital image of the simple algebra $M_8$. (c)~Rotate each pair to $X,Y$; the four stabilizer conditions then fix the $\mathbb{C}^8$ factor as the GHZ state. (d)~Sign flips of observables reduce every $\epsilon$ to $(+,-,-,-)$. By Jordan's lemma~\cite{Jordan1875} each pair acts irreducibly in dimension 1 or 2, and the three pairs commute, so a finite-dimensional realization is a direct sum of blocks of dimension $2^k$, $k$ the number of pairs acting two-dimensionally. Writing $AA'=c_1+is_1J_1$ with $s_1=\sin\phi_1$ ($\phi_1$ the Jordan angle; $s_1=0$ for a one-dimensional pair) and a Hermitian involution $J_1$, and likewise for the other pairs,
\begin{equation}
\chi_\epsilon^2=4+4\,(s_1s_2J_1J_2+s_2s_3J_2J_3+s_3s_1J_3J_1),
\label{eq:landau}
\end{equation}
with commuting $J_j$, so $\|\chi_\epsilon\|=2\sqrt{1+s_1s_2+s_2s_3+s_3s_1}$ on each block. A block of dimension $\le7$ has some $s_j=0$, hence value $\le2\sqrt2$; one of dimension $\le3$ has two, hence value $\le2$. CHSH on two pairs gives $2\sqrt2$ in $d=4$, and GHZ gives $4$ in $d=8$.
\end{proof}

Theorem~\ref{thm:rigid}(a)--(c) is a single-system self-test of the GHZ state: no spatial separation or tensor-product structure is assumed; the three factors are derived from the commutation pattern of $K_4$. This self-test is known: it is the three-qubit case of the contextuality-based certification of Santos, Jebarathinam and Augusiak~\cite{Santos2022}, whose commutation assumptions are exactly those of $L(K_4)$ and who also prove robustness; the proof above is short, uses no Jordan decomposition, and applies verbatim to commuting-operator realizations. In the tripartite Bell setting the corresponding robust self-test of Mermin's inequality is due to Kaniewski~\cite{Kaniewski2016}. Dimension-dependent bounds on noncontextuality witnesses go back to G\"uhne \emph{et al.}~\cite{Guhne2014}, who showed, for instance, that the Peres--Mermin witness is at most $4$ on a qubit and $4(\sqrt5-1)$ on a qutrit; part~(d) is the analogous staircase for the GHZ witness. Equation~\eqref{eq:landau} is the three-party analogue of Landau's CHSH identity~\cite{Landau1987}, and the plateau $2\sqrt2$ below dimension eight is the single-system counterpart of the bound $2\sqrt2$ on Mermin's operator for biseparable states~\cite{SeevinckUffink2002}. By Theorem~\ref{thm:cone}(a), deleting one context of a KS proof on $K_5$ leaves an AvN proof of $K_4$ on the same space, so every KS proof on the pentagram arrangement, Pauli or not, needs dimension at least eight; this also follows from the rigidity of the magic pentagram game~\cite{KalevMiller2017,ColadangeloStark2017} via~\cite{CleveMittal2014}. (Taking determinants of $S_v=\epsilon_v\id$ shows more simply that every parity KS proof needs even dimension.) The staircase is a property of the compatibility structure, not of the exclusivity graph: the CSW exclusivity graph~\cite{CSW2014} of the $K_4$ witness is the complement of the Shrikhande graph~\cite{SM}, for which Liu \emph{et al.}~\cite{Liu2023} reach the Lov\'asz bound with projectors spanning seven dimensions, while with the $K_4$ compatibility structure dimension seven allows at most $2\sqrt2<4$. In contrast to $K_4$, the atom $K_{2,3}$ has an AvN proof in dimension four, and four is its minimum: no arrangement has an AvN proof in dimension two, and a case analysis of commuting involutions on $\mathbb{C}^3$ excludes dimension three for $K_{2,3}$~\cite{SM}. The exclusion of dimension three also follows, by Lemma~\ref{lem:lift} and since $K_{2,3}$ is a minor of $K_{3,3}$, from the bound $4(\sqrt5-1)<6$ of G\"uhne \emph{et al.} on the Peres--Mermin witness of a qutrit.

\emph{Between the levels: the prism.}---The triangular prism $C_3\times K_2$ is a planar cubic graph on six contexts and nine observables, like $K_{3,3}$. It is not outerplanar (it contains a subdivision of $K_{2,3}$), so it admits an AvN proof but no KS proof. A three-qubit realization with nine distinct non-identity Pauli observables, context products $Z_1Z_2,\id,-Y_1Y_2X_3,X_1Y_2Y_3,Z_2Z_3,\id$ and AvN state $\ket{\mathrm{GHZ}}$ is given in the SM; its witness has spectrum $\{6,2^{(\times6)},-2\}$, so the GHZ state is its unique maximal violator. Being planar, the prism has no KS proof in any dimension~\cite{Paddock2023}, so in every realization the value $6$ is reached only on a proper subspace, whereas the Peres--Mermin square reaches it in every state. In the exclusivity-graph framework of Cabello, Severini and Winter~\cite{CSW2014} the two witnesses nevertheless have the same bounds: both exclusivity graphs (24 events, four per context) are 9-regular with clique number 4, and both have independence number $\alpha=5$, Lov\'asz number $\vartheta=6$ and fractional packing number $\alpha^*=6$~\cite{Lovasz1979,SM}, hence the same noncontextual bound $4$, quantum bound $6$ and exclusivity-principle bound $6$. The two graphs are not isomorphic (they have $112$ and $96$ triangles), but the triple $(\alpha,\vartheta,\alpha^*)$ does not separate a state-independent parity witness from a state-dependent one; the planarity of the arrangement graph does. This complements the observation of Cabello, Kleinmann and Budroni that a set of tests whose graph admits state-independent contextuality need not reveal it~\cite{CabelloKleinmannBudroni2015}.

\emph{Discussion.}---Outerplanarity is to state-dependent parity proofs what planarity is to state-independent ones. The two obstructions $K_4$ and $K_{2,3}$ are the arguments of GHZ (in Mermin's form) and of Peres, and the two Kuratowski obstructions arise from them by adding the stabilizer context. The identity of Theorem~\ref{thm:identity} is a certificate at the level of the algebra generated by the observables; it needs no state, no dimension and no finiteness, so it transfers verbatim to commuting-operator and quantum-field-theoretic realizations, where Theorem~\ref{thm:angle} bounds every state and Theorem~\ref{thm:existence} still provides AvN proofs since every type~III local algebra contains the three-qubit Pauli algebra. In the GHZ argument every context is a product of local measurements, whereas Peres' contexts $P$ and $Q$ contain the non-local products $X_1Y_2$ and $Y_1X_2$; which non-outerplanar arrangements admit AvN proofs with Bell-local contexts~\cite{GHZ1989,Cabello2001,Liu2024} is a natural further question. Others remain open: a characterization when observables may belong to more than two contexts, where parity arguments change character~\cite{OkayRaussendorf2020,Okay2017}; a rigidity theorem for the $K_{2,3}$ atom analogous to Theorem~\ref{thm:rigid}; whether any arrangement has an AvN proof in dimension three; and the exact value of $\Om$ on outerplanar arrangements that have no Hamiltonian cycle of even length. Odd cycles take the value of Ara\'ujo \emph{et al.}~\cite{Araujo2013}; numerically, the fan on five contexts ($C_5$ with two chords) takes the value of $C_5$, and two squares sharing a context take $1+3\sqrt3$, reached by the repeated-operator realization described after Theorem~\ref{thm:angle}~\cite{SM}. Is $\Om(H)$ always reached by chained-Bell observables along a closed walk in $H$?

\bibliography{refs}

\clearpage
\onecolumngrid
\begin{center}
{\large\textbf{Supplemental Material}}
\end{center}
\bigskip

\setcounter{equation}{0}
\setcounter{table}{0}
\setcounter{figure}{0}
\setcounter{section}{0}
\renewcommand{\theequation}{S\arabic{equation}}
\renewcommand{\thetable}{S\Roman{table}}
\renewcommand{\thefigure}{S\arabic{figure}}
\renewcommand{\thesection}{S\arabic{section}}
\renewcommand{\theHequation}{S\arabic{equation}}
\renewcommand{\theHtable}{S\Roman{table}}
\renewcommand{\theHfigure}{S\arabic{figure}}
\renewcommand{\theHsection}{S\arabic{section}}
\setcounter{secnumdepth}{1}
\renewenvironment{proof}[1][Proof]{\par\noindent\textit{#1.}\ }{\hfill$\square$\par\medskip}

This Supplemental Material contains the graph-theoretic background (Sec.~\ref{S:sec:graphs}), full proofs of Theorems~1--6 and of all lemmas of the main text (Secs.~\ref{S:sec:identity}--\ref{S:sec:rigid}), the explicit operator tables of the two atomic arguments and of their cones (Sec.~\ref{S:sec:atoms}), the attainment of the bound of Theorem~2 and the values of small outerplanar arrangements (Sec.~\ref{S:sec:identity}), the lifting along minors (Sec.~\ref{S:sec:existence}), the dimension staircase of the $K_4$ witness and the minimal dimension of the $K_{2,3}$ atom (Sec.~\ref{S:sec:rigid}), the exclusivity-graph invariants of the prism and the square (Sec.~\ref{S:sec:prism}), the results of the computations (Sec.~\ref{S:sec:computations}) and a description of the verification script (Sec.~\ref{S:sec:script}). Theorem, lemma and equation numbers without the prefix~S refer to the main text.

\section{Graph-theoretic background}\label{S:sec:graphs}

All graphs are finite. A \emph{multigraph} may have parallel edges but no loops. A \emph{subdivision} of a graph $K$ is obtained from $K$ by replacing edges with internally disjoint paths of length $\ge1$; a graph $H$ \emph{contains a subdivision of $K$} if some subgraph of $H$ is isomorphic to a subdivision of $K$. A \emph{minor} of $H$ is a multigraph obtained from $H$ by deleting edges, deleting vertices and contracting edges, where loops created by a contraction are deleted. For graphs $K$ of maximum degree $\le3$, such as $C_4$, $K_4$ and $K_{2,3}$, $H$ has $K$ as a minor iff $H$ contains a subdivision of $K$~\cite{Diestel2017}; in particular $H$ has a $C_4$ minor iff it has a cycle of length $\ge4$. A graph is \emph{outerplanar} if it has a plane drawing in which all vertices lie on the boundary of the outer face. Parallel edges can always be drawn as nearby parallel curves, so a multigraph is outerplanar (planar) iff its underlying simple graph is.

A \emph{one-page book embedding} of $H$ is a linear order $v_1<\dots<v_n$ of its vertices such that no two edges $v_iv_j$ and $v_kv_l$ are \emph{crossing}, i.e.\ satisfy $i<k<j<l$. (Drawing the vertices on a line and the edges as arcs in the upper half-plane, crossing edges are exactly the pairs of arcs that intersect.) The \emph{cone} $\cone(H)$ is $H$ with one new vertex $\ast$ joined to every vertex of $H$ by one edge.

\begin{sproposition}\label{S:prop:graph}
For a multigraph $H$ the following are equivalent.
\begin{enumerate}
\item[(a)] $H$ is outerplanar.
\item[(b)] $H$ has a one-page book embedding.
\item[(c)] $H$ contains no subdivision of $K_4$ and no subdivision of $K_{2,3}$; equivalently, $H$ has no $K_4$ or $K_{2,3}$ minor.
\item[(d)] $\cone(H)$ is planar.
\end{enumerate}
Similarly, $H$ is planar iff it has no $K_5$ or $K_{3,3}$ minor (Wagner's form of Kuratowski's theorem~\cite{Diestel2017}).
\end{sproposition}

\begin{proof}
(a)$\Leftrightarrow$(b) is the theorem of Bernhart and Kainen~\cite{BernhartKainen1979} (book thickness one iff outerplanar); for the direction (a)$\Rightarrow$(b) one adds edges to a maximal outerplanar supergraph, which is a triangulated polygon with a Hamiltonian outer cycle, lists the vertices along that cycle, cuts the cycle at one vertex, and deletes the added edges; (b)$\Rightarrow$(a) is immediate from the half-plane drawing. (a)$\Leftrightarrow$(c) is the theorem of Chartrand and Harary~\cite{ChartrandHarary1967}; see also~\cite{Syslo1979} and \cite[Ch.~4, Ex.~20 (5th ed.)]{Diestel2017}. (a)$\Leftrightarrow$(d): given an outerplanar drawing, place $\ast$ in the outer face and join it to all vertices without crossings; conversely, in a plane drawing of $\cone(H)$ delete $\ast$ and its edges, which leaves a drawing of $H$ in which all vertices lie on the boundary of the face that contained $\ast$~\cite{ChartrandHarary1967}.
\end{proof}

\begin{slemma}[rotation order around the apex]\label{S:lem:rotation}
Let $\cone(H)$ be drawn in the plane and let $v_1,\dots,v_n$ be the neighbours of $\ast$ in the cyclic order in which the edges $\ast v_i$ leave $\ast$. Then no two edges of $H$ have cyclically interleaved endpoints, and every linear order obtained by cutting the cyclic order is a one-page book embedding of $H$.
\end{slemma}

\begin{proof}
Suppose the edges $xy$ and $uw$ of $H$ have endpoints in the cyclic order $x,u,y,w$ around $\ast$. The path $x\ast y$ together with the edge $xy$ is a simple closed curve $C$. The edges $\ast u$ and $\ast w$ leave $\ast$ into opposite sides of $C$ (one between $\ast x$ and $\ast y$ in the rotation, the other in the complementary sector), and since neither edge crosses $C$ the vertices $u$ and $w$ lie on opposite sides of $C$. Then the edge $uw$ must cross $C$, which is impossible. Finally, two edges whose endpoints interleave on a line also interleave on the circle obtained by closing the line, so cutting the cyclic order gives a book embedding.
\end{proof}

Lemma~\ref{S:lem:rotation} is used by the script to obtain a book embedding from the planar embedding of $\cone(H)$ returned by the planarity test; the script then verifies the non-crossing condition combinatorially.

\begin{slemma}[minimal non-outerplanar multigraphs]\label{S:lem:minimal}
A non-outerplanar multigraph has at least six edges and at least four vertices. A non-outerplanar multigraph with four vertices contains $K_4$; one with six edges and no parallel edges is $K_4$ or $K_{2,3}$.
\end{slemma}

\begin{proof}
By Proposition~\ref{S:prop:graph}(c), $H$ contains a subdivision of $K_4$ (six edges, four vertices) or of $K_{2,3}$ (six edges, five vertices), and subdividing only increases both counts. On four vertices the only subdivision available is $K_4$ itself. With exactly six edges the subdivision is the atom itself.
\end{proof}

\section{Theorems 1 and 2: the operator identity and the angle bound}\label{S:sec:identity}

We restate the setting. For an arrangement $H=(V,E)$, a realization $(A_e)_{e\in E}$ on a Hilbert space $\mH$ consists of bounded operators with $A_e=A_e^\dagger$, $A_e^2=\id$, and $A_eA_f=A_fA_e$ whenever $e$ and $f$ share a vertex. The context product $S_v=\prod_{e\ni v}A_e$ is well defined because the factors commute; it is again a Hermitian involution, and $S_v=\id$ for isolated~$v$.

\begin{stheorem}[Theorem 1]\label{S:thm:S1}
If $v_1<\dots<v_n$ is a one-page book embedding of $H$, then
\begin{equation*}
S_{v_1}S_{v_2}\cdots S_{v_n}=\id
\end{equation*}
for every realization of $H$ on every Hilbert space.
\end{stheorem}

\begin{proof}
Induction on $|E|$. If $E=\emptyset$, every $S_v=\id$. Otherwise choose an edge $e=v_iv_j$ with $i<j$ and $j-i$ minimal, and let $E_0\subseteq E$ be the set of all edges with endpoints $\{v_i,v_j\}$; $E_0\ni e$ and $|E_0|=:r\ge1$.

\emph{Claim: no edge $f\notin E_0$ has an endpoint $v_k$ with $i<k<j$.} Let $f=v_kv_l$ with $i<k<j$. If $l\in\{i,\dots,j\}$ then $|l-k|<j-i$, contradicting the minimality of $j-i$ (note $l\neq k$ because $H$ has no loops, and $f\notin E_0$ excludes $\{k,l\}=\{i,j\}$). If $l<i$ or $l>j$ then $f$ and $e$ are crossing, contradicting the book embedding. This proves the claim; in particular $v_{i+1},\dots,v_{j-1}$ are isolated vertices, so $S_{v_k}=\id$ for $i<k<j$.

Let $P=\prod_{f\in E_0}A_f$. Any two edges of $E_0$ share both endpoints, so the factors commute, $P$ is well defined, and $P^2=\prod_{f\in E_0}A_f^2=\id$. Let $H'=H-E_0$ (same vertex set) with context products $S'_v$ for the restricted realization. Since the factors of $S_{v_i}$ commute we may write $S_{v_i}=S'_{v_i}P$, and likewise $S_{v_j}=PS'_{v_j}$; for $v\notin\{v_i,v_j\}$, $S_v=S'_v$. Hence
\begin{equation}
S_{v_i}S_{v_{i+1}}\cdots S_{v_{j-1}}S_{v_j}=S'_{v_i}P\,\id\cdots\id\,P S'_{v_j}=S'_{v_i}S'_{v_{i+1}}\cdots S'_{v_j},
\end{equation}
using $S'_{v_k}=\id$ for $i<k<j$, and therefore $S_{v_1}\cdots S_{v_n}=S'_{v_1}\cdots S'_{v_n}$. The order $v_1<\dots<v_n$ is a book embedding of $H'$ (a subgraph), so the induction hypothesis gives $S'_{v_1}\cdots S'_{v_n}=\id$.
\end{proof}

\begin{sremark}[group-theoretic form]\label{S:rem:group}
Let $W(H)$ be the group with generators $a_e$ ($e\in E$) and relations $a_e^2=1$ and $a_ea_f=a_fa_e$ whenever $e,f$ share a vertex; it is the right-angled Coxeter group of the line graph $L(H)$, and its unitary representations are exactly the realizations of $H$ (not only finite-dimensional ones). The proof above uses only the defining relations, so it proves $s_{v_1}\cdots s_{v_n}=1$ in $W(H)$, where $s_v=\prod_{e\ni v}a_e$. Consequently the identity holds in every unital representation, e.g.\ for realizations inside any von Neumann algebra, including the type~III local algebras of quantum field theory. The corresponding group for state-independent proofs is the solution group of~\cite{CleveMittal2014,CleveLiuSlofstra2017,Paddock2023}, which adds the relations $s_v=J^{b(v)}$ with $J$ central; Theorem~\ref{S:thm:S1} is a statement about $W(H)$ itself.
\end{sremark}

\begin{scorollary}[outerplanarity as a word problem]\label{S:cor:racg}
$H$ is outerplanar iff, for some ordering $v_1,\dots,v_n$ of its vertices, $s_{v_1}s_{v_2}\cdots s_{v_n}=1$ in $W(H)$. If $H$ is not outerplanar, this product is nontrivial in $W(H)$ for every ordering.
\end{scorollary}

\begin{proof}
If $H$ is outerplanar, Theorem~\ref{S:thm:S1} applies to a book order. If not, Theorem~3 provides a realization by signed Pauli strings with an AvN state; by Lemma~\ref{S:lem:S-pauli} its context products commute pairwise and multiply to $-\id$, so this unitary representation of $W(H)$ maps every ordered product of the $s_v$ to $-\id\neq\id$.
\end{proof}

Since the $s_v$ are products of commuting generators, they are well-defined elements of $W(H)$, and the word problem in a right-angled Coxeter group is solved by the cancellation of two equal letters separated only by letters commuting with them (Tits); the script checks Corollary~\ref{S:cor:racg} with this reduction.

\begin{sremark}[the order matters]\label{S:rem:order}
Let $H$ be the path $u-v-w-x$ with edges $e_1=uv$, $e_2=vw$, $e_3=wx$, and write $A_k=A_{e_k}$. Then $S_u=A_1$, $S_v=A_1A_2$, $S_w=A_2A_3$, $S_x=A_3$. The book order $(u,v,w,x)$ gives $A_1A_1A_2A_2A_3A_3=\id$, while $(u,w,v,x)$ gives $A_1A_2A_3A_1A_2A_3=A_1A_2(A_3A_1)A_2A_3$, which equals $\id$ iff $A_3A_1=A_1A_3$. In the two-qubit realization $A_1=X_1$, $A_2=X_2$, $A_3=Z_1$ the second product is $-\id$. The script reports how often random vertex orders fail on random outerplanar graphs.
\end{sremark}

\begin{stheorem}[Theorem 2, angle bound]\label{S:thm:angle}
If $H$ is outerplanar with $n\ge2$ contexts, then for every realization, every density operator $\rho$ and every $\epsilon\in\{\pm1\}^V$ with $\prod_v\epsilon_v=-1$,
\begin{equation}
\operatorname{Tr}\rho\,\chi_\epsilon\le n\cos\frac{\pi}{n}=n-2n\sin^2\frac{\pi}{2n}\le n-\frac2n,\qquad \chi_\epsilon=\sum_{v\in V}\epsilon_vS_v .
\label{S:eq:angleS}
\end{equation}
The bound is attained if $n$ is even and $H$ has a Hamiltonian cycle; it is not attained for odd cycles.
\end{stheorem}

We first isolate the operator-theoretic core.

\begin{slemma}[unitary chain lemma]\label{S:lem:chain}
Let $Q_1,\dots,Q_n$ ($n\ge2$) be unitaries on a Hilbert space $\mH$ with $Q_1Q_2\cdots Q_n=-\id$. Then for every unit vector $\psi$,
\begin{equation}
\sum_{k=1}^n\operatorname{Re}\langle\psi|Q_k|\psi\rangle\le n\cos\frac{\pi}{n}.
\label{S:eq:chain}
\end{equation}
\end{slemma}

\begin{proof}
Regard $\mH$ as a real inner-product space with $\langle x,y\rangle_{\mathbb R}=\operatorname{Re}\langle x|y\rangle$. Its unit sphere carries the geodesic distance $d(x,y)=\arccos\langle x,y\rangle_{\mathbb R}\in[0,\pi]$, which is a metric (the great-circle distance on the unit sphere of a real inner-product space; the triangle inequality is the spherical triangle inequality, valid in any dimension since three points span at most a three-dimensional subspace). A unitary $U$ of $\mH$ is real-orthogonal for $\langle\cdot,\cdot\rangle_{\mathbb R}$, so $d(Ux,Uy)=d(x,y)$.

Let $T_k=Q_1Q_2\cdots Q_k\psi$ for $0\le k\le n$, so $T_0=\psi$ and $T_n=-\psi$, whence $d(T_0,T_n)=\pi$. For $1\le k\le n$ put $U_k=Q_1\cdots Q_{k-1}$ (unitary, $U_1=\id$); then $T_{k-1}=U_k\psi$ and $T_k=U_kQ_k\psi$, so by invariance $d(T_{k-1},T_k)=d(\psi,Q_k\psi)=:\theta_k$, with $\cos\theta_k=\operatorname{Re}\langle\psi|Q_k|\psi\rangle$. The triangle inequality gives
\begin{equation}
\pi=d(T_0,T_n)\le\sum_{k=1}^n d(T_{k-1},T_k)=\sum_{k=1}^n\theta_k,\qquad\theta_k\in[0,\pi].
\end{equation}
The left side of Eq.~\eqref{S:eq:chain} is $\sum_k\cos\theta_k$, so it remains to show: if $\theta_1,\dots,\theta_n\in[0,\pi]$ and $\sum_k\theta_k\ge\pi$, then $\sum_k\cos\theta_k\le n\cos(\pi/n)$.

Since $\cos$ is decreasing on $[0,\pi]$, we may decrease the $\theta_k$ (keeping them in $[0,\pi]$) until $\sum_k\theta_k=\pi$ without decreasing $\sum_k\cos\theta_k$; assume this from now on. Two angles larger than $\pi/2$ would sum to more than $\pi$, so at most one angle exceeds $\pi/2$.

\emph{Case 1: all $\theta_k\le\pi/2$.} The function $\cos$ is concave on $[0,\pi/2]$, so Jensen's inequality gives $\sum_k\cos\theta_k\le n\cos(\frac1n\sum_k\theta_k)=n\cos(\pi/n)$.

\emph{Case 2: one angle, say $\theta_1$, exceeds $\pi/2$.} Put $t=\pi-\theta_1\in[0,\pi/2)$. The other $n-1$ angles lie in $[0,t]\subseteq[0,\pi/2]$ and sum to $t$, so Jensen's inequality on $[0,\pi/2]$ gives $\sum_{k\ge2}\cos\theta_k\le(n-1)\cos\frac{t}{n-1}$, and $\cos\theta_1=-\cos t$. Hence $\sum_k\cos\theta_k\le h(t):=(n-1)\cos\frac{t}{n-1}-\cos t$. Now $h'(t)=\sin t-\sin\frac{t}{n-1}\ge0$ on $[0,\pi/2]$, because $0\le\frac{t}{n-1}\le t\le\frac\pi2$ and $\sin$ is increasing on $[0,\pi/2]$. So $h(t)\le h(\pi/2)=(n-1)\cos\frac{\pi}{2(n-1)}$, which is the value of $\sum_k\cos\theta_k$ at $(\theta_1,\dots,\theta_n)=(\frac\pi2,\frac{\pi}{2(n-1)},\dots,\frac{\pi}{2(n-1)})$: angles in $[0,\pi/2]$ with sum $\pi$, covered by Case~1. Hence $h(t)\le n\cos(\pi/n)$.
\end{proof}

\begin{sremark}[on the angle step]
Jensen's inequality cannot be applied on all of $[0,\pi]$, because $\cos$ is concave only on $[0,\pi/2]$ and convex on $[\pi/2,\pi]$; this is why the case split above is needed. For $n\ge3$ the bound is attained only at $\theta_1=\dots=\theta_n=\pi/n$ (equality in Case~1 forces equal angles; in Case~2, $h(t)<h(\pi/2)$ for $t<\pi/2$ and $h(\pi/2)<n\cos(\pi/n)$ by strict concavity), i.e.\ with the points $T_0,\dots,T_n$ equally spaced on a great semicircle. For $n=2$ the bound is $0$, attained by every chain $Q$, $-Q^{-1}$. The scalars $Q_k=e^{i\pi/n}\id$ show that Lemma~\ref{S:lem:chain} is sharp for unitaries; for the Hermitian involutions of Theorem~\ref{S:thm:angle}, sharpness is Proposition~\ref{S:prop:tight}.
\end{sremark}

\begin{proof}[Proof of Theorem~\ref{S:thm:angle}]
By convexity it suffices to take a unit vector $\psi$. Let $v_1<\dots<v_n$ be a book embedding (Proposition~\ref{S:prop:graph}) and $Q_k=\epsilon_{v_k}S_{v_k}$. These are Hermitian involutions, hence unitaries, with $Q_1\cdots Q_n=(\prod_k\epsilon_{v_k})\,S_{v_1}\cdots S_{v_n}=-\id$ by Theorem~\ref{S:thm:S1}. Lemma~\ref{S:lem:chain} gives $\langle\psi|\chi_\epsilon|\psi\rangle=\sum_k\langle\psi|Q_k|\psi\rangle\le n\cos(\pi/n)$.

Mixed states follow by convexity, and states of a $C^*$-algebra containing the observables through the GNS representation. The last inequality in Eq.~\eqref{S:eq:angleS} uses $\sin x\ge2x/\pi$ on $[0,\pi/2]$. Attainment is Proposition~\ref{S:prop:tight}(a); for odd cycles the maximum is Eq.~\eqref{S:eq:ncycle}, which is strictly smaller than $n\cos(\pi/n)$~\cite{Araujo2013}.
\end{proof}

\begin{sproposition}[values of small outerplanar arrangements]\label{S:prop:tight}
\begin{enumerate}
\item[(a)] If $H$ is outerplanar and has a Hamiltonian cycle of even length $n$, then $\Om(H)=n\cos(\pi/n)$. This covers every $2$-connected outerplanar $H$ with $n$ even, whose outer face is bounded by a Hamiltonian cycle.
\item[(b)] For odd $n$, $\Om(C_n)=\frac{3n\cos(\pi/n)-n}{1+\cos(\pi/n)}<n\cos(\pi/n)$~\cite{Araujo2013}; e.g.\ $\Om(C_5)=3.944<4.045$.
\item[(c)] Let $H_8$ consist of two $4$-cycles sharing one vertex ($n=7$). Then $\Om(H_8)\ge1+3\sqrt3\approx6.196$, which exceeds the value $3+2\sqrt2\approx5.828$ of a single square and lies below $7\cos(\pi/7)\approx6.307$; moment-matrix upper bounds agree with $1+3\sqrt3$ numerically (Sec.~\ref{S:sec:computations}).
\end{enumerate}
\end{sproposition}

\begin{proof}
(a) Number the edges of the Hamiltonian cycle $e_0,\dots,e_{n-1}$ in cyclic order, let $v_k$ ($1\le k\le n-1$) be the common vertex of $e_{k-1}$ and $e_k$ and $v_0$ that of $e_{n-1}$ and $e_0$, and put
\begin{equation}
A_{e_k}=\cos\tfrac{k\pi}{n}\,Z+\sin\tfrac{k\pi}{n}\,X\quad\text{on qubit 1 for even }k,\ \text{on qubit 2 for odd }k,
\end{equation}
and $A_e=\id$ on every edge not on the cycle. Two cycle edges share a vertex only if they are consecutive, and consecutive edges act on different qubits (for the pair $e_{n-1},e_0$ because $n-1$ is odd), so this is a realization; $S_{v_k}=A_{e_{k-1}}A_{e_k}$. For $\ket{\Phi^+}=(\ket{00}+\ket{11})/\sqrt2$ and real unit vectors $a,b$ in the $xz$-plane, $\langle\Phi^+|(a\cdot\vec\sigma)\otimes(b\cdot\vec\sigma)|\Phi^+\rangle=a\cdot b$, so $\langle S_{v_k}\rangle=\cos\frac\pi n$ for $1\le k\le n-1$ and $\langle S_{v_0}\rangle=\cos\frac{(n-1)\pi}{n}=-\cos\frac\pi n$. With $\epsilon_{v_0}=-1$ and $\epsilon_v=+1$ otherwise, $\langle\chi_\epsilon\rangle=n\cos\frac\pi n$, and Theorem~\ref{S:thm:angle} gives the matching upper bound. For $H=C_n$ this is the chained Bell inequality with the settings of Braunstein and Caves~\cite{BraunsteinCaves1990}. For a $2$-connected outerplanar graph the boundary of the outer face is a Hamiltonian cycle (every vertex lies on it and, by $2$-connectivity, it is a cycle).

(b) is the result of~\cite{Araujo2013} for the $n$-cycle scenario.

(c) Label the vertices $0,\dots,6$ with squares $0\,1\,2\,3$ and $0\,4\,5\,6$, and edges $a=01$, $b=12$, $c=23$, $d=30$, $p=04$, $q=45$, $r=56$, $s=60$. Give $a,b,c,d,q,r$ the chained-Bell operators $A_{e_0},\dots,A_{e_5}$ of a $6$-cycle, in this order, and put $A_p=A_d$, $A_s=A_a$. Every context consists of operators on different qubits or of equal operators, so this is a realization. The shared context has $S_0=A_aA_dA_dA_a=\id$, and the other six contexts are $A_aA_b,A_bA_c,A_cA_d,A_dA_q,A_qA_r,A_rA_a$: a chained-Bell hexagon. With $\epsilon=-1$ on the context $\{r,s\}$ the value is $1+6\cos\frac\pi6=1+3\sqrt3$. A single square, with identities elsewhere, gives $2\sqrt2+3$.
\end{proof}

\begin{sremark}[relation to chained Bell inequalities]
For even $n$, Proposition~\ref{S:prop:tight}(a) with $H=C_n$ and Theorem~\ref{S:thm:angle} give the Tsirelson bound $n\cos(\pi/n)$ of the chained Bell inequality: Braunstein and Caves introduced the inequality and the settings above~\cite{BraunsteinCaves1990}, and Wehner proved, by a semidefinite program, that no quantum strategy does better~\cite{Wehner2006}; Ara\'ujo \emph{et al.}~\cite{Araujo2013} treat the $n$-cycle scenario in general. (Xiao \emph{et al.}~\cite{Xiao2023} bound the chained value for two-qubit states through the singular values of the correlation matrix, a different, state-dependent result.) Lemma~\ref{S:lem:chain} gives a short proof that needs no tensor-product structure and no commutation beyond the contexts, and by Theorem~\ref{S:thm:S1} the same bound governs every outerplanar arrangement with $n$ contexts, whatever its chords and parallel edges. The script tests Eq.~\eqref{S:eq:chain} on random unitary chains and by an adversarial search over the unitaries, and Eq.~\eqref{S:eq:angleS} on random outerplanar multigraphs with random non-Pauli realizations.

\emph{Pauli observables.} Theorem~3 provides AvN proofs by Pauli operators for every non-outerplanar arrangement; at level~(ii) Pauli observables are more restricted. Choudhary and Barbosa~\cite{ChoudharyBarbosa2025} call a realization of the $n$-cycle scenario by Pauli observables faithful if two observables commute only when they share a context, and show that for $n>4$ no faithful Pauli realization is contextual for any state, whereas every faithful Pauli realization of the $4$-cycle reaches the Tsirelson bound $2\sqrt2$ (for instance $Z_1,Z_2,X_1,X_2$ around $C_4$). In the present setting additional commutations are allowed, and lifting this CHSH realization along subdivisions (Lemma~\ref{S:lem:S-lift}) gives Pauli realizations of $C_n$ with value $n-4+2\sqrt2>n-2$, in which the repeated observable commutes with its copies on non-adjacent edges. Thus for $n\ge5$ a Pauli realization of $C_n$ can exceed $n-2$ only if some non-adjacent observables commute; the observables of Proposition~\ref{S:prop:tight}(a) that attain $n\cos(\pi/n)$ are not Pauli observables.
\end{sremark}

The gap $n-n\cos(\pi/n)=2n\sin^2(\pi/2n)\ge2n\cdot(1/n)^2=2/n$ (using $\sin x\ge2x/\pi$ on $[0,\pi/2]$) is a dimension-independent certificate that an outerplanar arrangement is not approximately AvN. The weaker bound $n-2/n$ also follows directly from Theorem~\ref{S:thm:S1} by telescoping with the chordal distance $\|x-y\|$ in place of $d$ and the Cauchy--Schwarz inequality.

\section{The two atoms}\label{S:sec:atoms}

\begin{table}[b]
\caption{The $K_4$ atom (Mermin's form of the GHZ argument~\cite{Mermin1990PT,GHZ1989,GHSZ1990}). $X_j,Y_j$ are the Pauli operators of qubit $j$. Each observable belongs to exactly the two listed contexts. The four context products commute and multiply to $-\id$; the GHZ state $(\ket{000}+\ket{111})/\sqrt2$ is a joint eigenvector with the listed eigenvalues.}
\label{S:tab:K4}
\begin{ruledtabular}
\begin{tabular}{lll}
context $v$ & observables & $S_v$, eigenvalue on $\ket{\mathrm{GHZ}}$\\
\colrule
$c_0$ & $X_1,\;X_2,\;X_3$ & $XXX$, $+1$\\
$c_1$ & $X_1,\;Y_2,\;Y_3$ & $XYY$, $-1$\\
$c_2$ & $Y_1,\;X_2,\;Y_3$ & $YXY$, $-1$\\
$c_3$ & $Y_1,\;Y_2,\;X_3$ & $YYX$, $-1$\\
\end{tabular}
\end{ruledtabular}
\end{table}

\begin{table}[b]
\caption{The $K_{2,3}$ atom: a six-observable singlet argument of Peres type~\cite{Peres1990}, obtained from the Peres--Mermin square by deleting its stabilizer context. The singlet $(\ket{01}-\ket{10})/\sqrt2$ is a joint eigenvector; the five context products commute and multiply to $-\id$. Deleting the two trivial apex edges of the cone leaves the Peres--Mermin square (rows $P$, $Q$, $\ast$; columns $R_1$, $R_2$, $R_3$).}
\label{S:tab:K23}
\begin{ruledtabular}
\begin{tabular}{lll}
context $v$ & observables & $S_v$, eigenvalue on $\ket{\psi^-}$\\
\colrule
$P$ & $X_1,\;Y_2,\;X_1Y_2$ & $\id$, $+1$\\
$Q$ & $Y_1,\;X_2,\;Y_1X_2$ & $\id$, $+1$\\
$R_1$ & $X_1,\;X_2$ & $X_1X_2$, $-1$\\
$R_2$ & $Y_2,\;Y_1$ & $Y_1Y_2$, $-1$\\
$R_3$ & $X_1Y_2,\;Y_1X_2$ & $Z_1Z_2$, $-1$\\
\colrule
$\ast$ (apex) & $S_P,S_Q,S_{R_1},S_{R_2},S_{R_3}=\id,\id,X_1X_2,Y_1Y_2,Z_1Z_2$ & $-\id$\\
\end{tabular}
\end{ruledtabular}
\end{table}

Tables~\ref{S:tab:K4} and~\ref{S:tab:K23} list the two atomic arrangements. The verification of Lemma~1 is a direct computation, carried out exactly by the script; we record the two operator identities:
\begin{align}
S_{c_0}S_{c_1}S_{c_2}S_{c_3}&=(XXYY)\otimes(XYXY)\otimes(XYYX)=\id\otimes(-\id)\otimes\id=-\id,\\
S_PS_QS_{R_1}S_{R_2}S_{R_3}&=\id\cdot\id\cdot(X_1X_2)(Y_1Y_2)(Z_1Z_2)=(XYZ)\otimes(XYZ)=(i\id)\otimes(i\id)=-\id,
\end{align}
where in the first line each parenthesis is the ordered product of the operators acting on one qubit, and $XY=iZ$, $XYZ=i\id$.

Historically, Peres~\cite{Peres1990} derived a contradiction for two spin-$\frac12$ particles in the singlet state from six observables built from $x$ and $y$ spin components, using the perfect singlet anticorrelations and the product rule; Mermin~\cite{Mermin1990PRL,Mermin1993} removed the state dependence by enlarging the set to the nine observables of the square. The cluster-state form quoted in the main text is the arrangement with contexts $P'=\{Z_1,Z_2,Z_1Z_2\}$, $Q'=\{X_1,X_2,X_1X_2\}$ (degree 3) and $R'_1=\{Z_1,X_2\}$, $R'_2=\{X_1,Z_2\}$, $R'_3=\{Z_1Z_2,X_1X_2\}$ (degree 2), context products $\id,\id,Z_1X_2,X_1Z_2,-Y_1Y_2$ (product $-\id$), and AvN state the two-qubit cluster state $\ket{C}$ stabilized by $Z_1X_2$ and $X_1Z_2$~\cite{Briegel2001}; with $\epsilon=(+,+,+,+,-)$ the witness $\chi_\epsilon=2\id+Z_1X_2+X_1Z_2+Y_1Y_2$ has spectrum $(5,1,1,1)$. It is the same atom up to a local Clifford unitary $U=U_1\otimes U_2$, where $U_1$ acts on qubit~1 by the cyclic permutation $X\mapsto Z\mapsto Y\mapsto X$ (a rotation by $2\pi/3$ about the axis $(1,1,1)$) and $U_2$ on qubit~2 by the quarter turn about the $x$ axis, $X\mapsto X$, $Y\mapsto Z$, $Z\mapsto-Y$. Conjugation by $U$ maps the six observables of Table~\ref{S:tab:K23} as $X_1\mapsto Z_1$, $Y_2\mapsto Z_2$, $X_1Y_2\mapsto Z_1Z_2$, $Y_1\mapsto X_1$, $X_2\mapsto X_2$, $Y_1X_2\mapsto X_1X_2$, hence the contexts $P,Q,R_1,R_2,R_3$ to $P',Q',R'_1,R'_2,R'_3$. The singlet, stabilized by $-X_1X_2$ and $-Y_1Y_2$, is mapped to the state stabilized by $-Z_1X_2$ and $-X_1Z_2$, which is $Z_1Z_2\ket{C}$ up to a phase; it is an AvN state with $\epsilon=(+,+,-,-,-)$, and the cluster state $\ket{C}$ is the AvN state with $\epsilon=(+,+,+,+,-)$. (A Hadamard gate on qubit~2 alone does not suffice: it maps the singlet to a cluster-type state, but the context $P$ to $\{X_1,-Y_2,-X_1Y_2\}$, not to $P'$.) The script verifies the map $U$ and both forms. Table~\ref{S:tab:K23} is the sub-arrangement of the square obtained by deleting its stabilizer row $\{X_1X_2,Y_1Y_2,Z_1Z_2\}$, which is one of the six-observable singlet arguments contained in the square; by Theorem~4(a) every deletion of one context of the square gives an AvN proof on $K_{2,3}$ (plus two edges carrying $\id$); the script checks all six deletions and finds in each case that the five remaining context products commute and that the whole two-qubit space is spanned by AvN states, so nothing depends on which six observables Peres chose. The GHZ argument in the four-context form of Table~\ref{S:tab:K4} is Mermin's~\cite{Mermin1990PT}; adjoining the four products as a fifth context gives his pentagram~\cite{Mermin1990PRL}.

\begin{sremark}[distinct and non-trivial observables]\label{S:rem:distinct}
The lifting lemma (Lemma~2) uses the identity operator on edges outside the subdivision and repeats an operator along a subdivided path. If one insists on pairwise distinct, non-scalar observables, adjoin an ancilla qubit in the state $\ket0$ and multiply the operator of each such edge by an ancilla Pauli $Z$ or by $\id$ so that the two occurrences along a path differ (e.g.\ $A_e\otimes\id$ and $A_e\otimes Z$); context commutation is preserved, the new context products act on the ancilla as $\id$ or $Z$, and $\psi\otimes\ket0$ remains a joint eigenvector with the same eigenvalue product. Several ancilla qubits make all operators distinct. The classical parity argument never required distinctness: it works for any value assignment to the edges.
\end{sremark}

\section{Theorem 3 and lifting along minors}\label{S:sec:existence}

\begin{slemma}[Lemma 2]\label{S:lem:S-lift}
Let $(A_e)_{e\in E(H)}$ be a realization of $H$ on $\mH$. For a state $\rho$ and signs $\epsilon$ with $\prod_v\epsilon_v=-1$ write $\mathrm{ex}=\operatorname{Tr}\rho\,\chi_\epsilon-(n-2)$.
\begin{enumerate}
\item[(a)] (Adding edges and vertices.) If $H\subseteq H'$, then setting $A_e=\id$ for $e\in E(H')\setminus E(H)$, and $\epsilon_v=+1$ for $v\in V(H')\setminus V(H)$, gives a realization of $H'$ on $\mH$ with the same $\mathrm{ex}$ for every $\rho$.
\item[(b)] (Subdividing.) If $H'$ is obtained from $H$ by subdividing an edge $e$ into $e_1,e_2$ with a new vertex $w$, then setting $A_{e_1}=A_{e_2}=A_e$ and $\epsilon_w=+1$ gives a realization of $H'$ with the same $\mathrm{ex}$ for every $\rho$.
\item[(c)] (Splitting a vertex, i.e.\ undoing a contraction.) Let $H'$ have an edge $e=uv$ with no parallel copies, and let $H=H'/e$, with $u,v$ merged into $w$. Keep $A_f$ for $f\neq e$ and set $A_e=\prod_{f\ni u,\,f\neq e}A_f$, $\epsilon_u=+1$, $\epsilon_v=\epsilon_w$. This is a realization of $H'$ with the same $\mathrm{ex}$ for every $\rho$.
\item[(d)] (Trivial edges.) In an AvN or KS proof, an edge $e=uv$ with $A_e=c\id$, $c=\pm1$, may be deleted, and an edge with operator $\pm\id$ may be added between any two vertices, without destroying the AvN or KS property.
\end{enumerate}
In (a)--(c) the new context products are $\id$ on the new contexts and unchanged (in (c): $S_v$ equal to the old $S_w$) on the others. Hence a joint eigenvector of the context products remains one, with the same product of eigenvalues, and a KS proof remains a KS proof. In particular AvN and KS proofs lift from any minor $K$ of $H$ to $H$, on the same space and with the same AvN states.
\end{slemma}

\begin{proof}
(a) The identity commutes with everything, so the enlarged family is a realization. For $v\in V(H)$ the product $S_v$ is unchanged; for $v\in V(H')\setminus V(H)$ all incident edges carry $\id$, so $S_v=\id$; the witness value and $n$ both grow by $|V(H')\setminus V(H)|$. (b) $A_{e_1}$ and $A_{e_2}$ commute (they are equal), so the new context at $w$ is commutative with $S_w=A_e^2=\id$. At the old endpoints of $e$ exactly one of $e_1,e_2$ replaces $e$, with the same operator, so their products are unchanged; the witness value and $n$ grow by $1$. (c) The edges $f\neq e$ at $u$ and at $v$ are exactly the edges at $w$ in $H$ (no loops arise since $e$ has no parallel copies), so they pairwise commute; hence $A_e$ is a Hermitian involution commuting with all of them, and the contexts at $u$ and $v$ are commutative. Then $S_u=A_e\prod_{f\ni u,f\neq e}A_f=A_e^2=\id$ and $S_v=A_e\prod_{f\ni v,f\neq e}A_f=S_w$, while all other contexts are unchanged; the witness value and $n$ grow by $1$. (d) Deleting $e$ replaces $S_u$ by $cS_u$ and $S_v$ by $cS_v$ (and $c$ is central); the eigenvalues or scalars change by $c$ each, so their product changes by $c^2=1$. Adding an edge with operator $\pm\id$ is the inverse operation; commutation is unaffected. The final statement follows because every minor of $H$ is obtained by deleting edges and vertices and contracting edges, and the steps (a), (c) undo these one at a time (parallel copies of an edge to be contracted are deleted first and restored by (a)).
\end{proof}

\begin{scorollary}[minor-monotone excess]\label{S:cor:excess}
Let $\mathrm{Ex}(H)=\Om(H)-(n-2)\in[0,2]$. If $K$ is a minor of $H$, then $\mathrm{Ex}(K)\le\mathrm{Ex}(H)$, and if the supremum $\Om(K)$ is attained, then so is the corresponding value $\Om(K)+(|V(H)|-|V(K)|)$ for $H$. In particular, if $H$ has a cycle of length $\ge4$ then $\Om(H)\ge n-4+2\sqrt2$, and if $H$ has a $K_4$ or $K_{2,3}$ minor then $\Om(H)=n$ is attained.
\end{scorollary}

\begin{proof}
Lemma~\ref{S:lem:S-lift} maps every realization, state and admissible $\epsilon$ for $K$ to ones for $H$ with the same excess. A cycle of length $\ge4$ contracts to $C_4$, and $\mathrm{Ex}(C_4)=2\sqrt2-2$ is attained by the CHSH realization (Proposition~\ref{S:prop:tight}(a)); $K_4$ and $K_{2,3}$ have excess $2$, attained by Lemma~1.
\end{proof}

\begin{stheorem}[Theorem 3]
If $H$ is not outerplanar, then $H$ admits an AvN proof by signed Pauli operators on three qubits; two qubits suffice if $H$ has a $K_{2,3}$ minor.
\end{stheorem}

\begin{proof}
By Proposition~\ref{S:prop:graph}(c), $H$ has a $K_4$ or a $K_{2,3}$ minor; equivalently, $H$ contains a subgraph $K'$ which is a subdivision of $K_4$ or of $K_{2,3}$. By Lemma~1 the atom has a Pauli AvN proof (three qubits for $K_4$, two for $K_{2,3}$). Lemma~\ref{S:lem:S-lift}(b) applied to each subdivided edge gives a Pauli AvN proof of $K'$; Lemma~\ref{S:lem:S-lift}(a) gives one of $H\supseteq K'$. All operators used are signed Pauli strings or $\id$.
\end{proof}

\begin{scorollary}[dimension-independence]\label{S:cor:dim}
For every arrangement $H$ the following are equivalent: $H$ admits an AvN proof on some Hilbert space; $H$ admits an AvN proof in some finite dimension; $H$ admits an AvN proof by Pauli operators on three qubits. Moreover, for every AvN proof of $H$ there is one in which the context products pairwise commute and multiply to $-\id$.
\end{scorollary}

\begin{proof}
If an AvN proof exists on any space, Theorem~\ref{S:thm:S1} shows that $H$ is not outerplanar, and Theorem~3 gives a three-qubit Pauli proof; Lemma~3 gives the last statement.
\end{proof}

\section{Theorem 4: cone duality}\label{S:sec:cone}

\begin{slemma}[Lemma 3]\label{S:lem:S-pauli}
Let $(A_e,\psi)$ be an AvN proof of $H$ in which every $A_e$ is a signed Pauli string on $m$ qubits. Then the $S_v$ pairwise commute and $\prod_vS_v=-\id$ (in any order).
\end{slemma}

\begin{proof}
A product of commuting signed Pauli strings is a signed Pauli string, so each $S_v$ is one. Two Pauli strings either commute or anticommute. If $S_uS_v=-S_vS_u$, then $S_uS_v\psi=\epsilon_u\epsilon_v\psi$ and $S_vS_u\psi=\epsilon_u\epsilon_v\psi$, so $\epsilon_u\epsilon_v\psi=-\epsilon_u\epsilon_v\psi$ and $\psi=0$, a contradiction. Hence all $S_v$ commute and $\Pi=\prod_vS_v$ is a Hermitian element of the Pauli group. Write each Pauli string as $i^{\alpha}X^{x}Z^{z}$ with $x,z\in\mathbb{F}_2^m$; the vector $(x,z)$ of a product is the sum of the vectors of the factors. Every edge contributes its vector to exactly two of the $S_v$, so the vector of $\Pi$ is $0$ and $\Pi=c\id$ with $c\in\{\pm1,\pm i\}$; Hermiticity forces $c=\pm1$, and $\Pi\psi=(\prod_v\epsilon_v)\psi=-\psi$ gives $c=-1$.
\end{proof}

\begin{stheorem}[Theorem 4]
$H$ admits an AvN proof iff $\cone(H)$ admits a KS proof.
\begin{enumerate}
\item[(a)] If $(A_e)$ is a KS proof of an arrangement $G$ and $\ast\in V(G)$, then the restriction of $(A_e)$ to the edges not incident with $\ast$ is an AvN proof of $G-\ast$, on the same Hilbert space, and every joint eigenvector of the observables of the context $\ast$ is an AvN state.
\item[(b)] If $(A_e,\psi)$ is an AvN proof of $H$ with pairwise commuting $S_v$ and $\prod_vS_v=-\id$ (in particular, any Pauli AvN proof), then assigning $S_v$ to the edge $\ast v$ gives a KS proof of $\cone(H)$ on the same Hilbert space.
\end{enumerate}
\end{stheorem}

\begin{proof}
(a) For $v\neq\ast$ let $B_v$ be the product of the observables on the edges joining $\ast$ and $v$ ($B_v=\id$ if there are none; for $G=\cone(H)$ it is the observable on the edge $\ast v$), and let $\epsilon_u$ be the KS signs of $G$. These observables all lie in the context $\ast$, so they commute, $B_v$ is a Hermitian involution, and the $B_v$ pairwise commute with $\prod_vB_v=S_\ast=\epsilon_\ast\id$. In $G-\ast$ the context at $v$ lost exactly the edges joining it to $\ast$, so its product is $S'_v=S_vB_v=\epsilon_vB_v$ (using $B_v^2=\id$ and commutation within the context). For $\delta\in\{\pm1\}^{V(G)\setminus\{\ast\}}$ let $E_\delta=\prod_v\frac12(\id+\delta_vB_v)$; these are commuting projections with $\sum_\delta E_\delta=\id$ and $B_vE_\delta=\delta_vE_\delta$, so some $E_\delta\neq0$, and for a unit vector $\psi$ in its range $B_v\psi=\delta_v\psi$ for all $v$. Then $S'_v\psi=\epsilon_v\delta_v\psi$ and $\prod_v\epsilon_v\delta_v=\bigl(\prod_{v\neq\ast}\epsilon_v\bigr)\epsilon_\ast=\prod_{u\in V(G)}\epsilon_u=-1$, because $\prod_v\delta_v\psi=\prod_vB_v\psi=\epsilon_\ast\psi$. This works in any dimension since the $B_v$ are involutions (their joint spectral projections are the $E_\delta$). The same argument shows that every joint eigenvector of the $B_v$ is an AvN state.

(b) $S_v$ is a product of the observables of the context $v$, so it commutes with each of them, and the enlarged context $\{A_e:e\ni v\}\cup\{S_v\}$ is commutative with product $S_v\cdot S_v=\id$. The apex context $\{S_v\}_{v\in V}$ is commutative by hypothesis with product $-\id$. All context products of $\cone(H)$ are scalars with total sign $(+1)^{n}\cdot(-1)=-1$.

Equivalence. $\Leftarrow$ is (a) with $G=\cone(H)$. $\Rightarrow$: an AvN proof of $H$ shows that $H$ is not outerplanar (Theorem~\ref{S:thm:S1}); Theorem~3 gives a Pauli AvN proof; Lemma~\ref{S:lem:S-pauli} and (b) give a KS proof of $\cone(H)$.
\end{proof}

\begin{sremark}[Arkhipov's theorem for apex graphs]
Combining Theorem~4 with Proposition~\ref{S:prop:graph}(d): $\cone(H)$ admits a KS proof iff $H$ admits an AvN proof iff $H$ is not outerplanar iff $\cone(H)$ is not planar. This is Arkhipov's theorem~\cite{Arkhipov2012} for graphs having a vertex adjacent to all others, proved without the planar edge-contraction argument used there (the book-embedding induction replaces it). It does not cover general planar graphs.
\end{sremark}

\begin{sremark}[why Theorem 1 does not follow from Arkhipov's theorem]\label{S:rem:directsum}
One might try to prove Theorem~\ref{S:thm:S1} by passing from an AvN proof of an outerplanar $H$ to a KS proof of the planar graph $\cone(H)$ and invoking Arkhipov's theorem. This requires the apex construction (b), whose hypothesis $\prod_vS_v=-\id$ on the whole space can fail for a general AvN proof: let $(A_e)$ be the GHZ realization of $K_4$ on $\mathbb{C}^8$ and let $A'_e=A_e\oplus1$ on $\mathbb{C}^8\oplus\mathbb{C}$. Then $(A'_e)$ is a realization, $\psi'=\ket{\mathrm{GHZ}}\oplus0$ satisfies Eq.~(1), but $\prod_vS'_v=(-\id_8)\oplus1$ is not a scalar, and the apex context has a non-scalar product, so the construction does not yield a KS proof (the script checks this). In this example one can restrict to the invariant subspace $\mathbb{C}^8$, but no general argument of this kind is needed: Theorem~\ref{S:thm:S1} settles the question at the level of the algebra.
\end{sremark}

\begin{sremark}[compression]\label{S:rem:compress}
For $K_4$ such a restriction always exists: by Theorem~\ref{S:thm:S-rigid}(b),(c), every AvN realization of $K_4$ restricts to the invariant subspace $\mH_0\cong\mathbb{C}^8\otimes\mathcal K$, on which the context products are $\pm XXX,\pm XYY,\pm YXY,\pm YYX$ (tensored with $\id_{\mathcal K}$, in the frame of Theorem~\ref{S:thm:S-rigid}(c)), which commute and multiply to $-\id$; Theorem~4(b) then applies on $\mH_0$. Whether every AvN realization of every arrangement has an invariant subspace containing an AvN state on which the context products commute and multiply to $-\id$ is open; a positive answer would make the direction $\Rightarrow$ of Theorem~4 constructive for every AvN proof.
\end{sremark}

\begin{sremark}[relation to a conjecture of Kim and Abramsky]
Kim and Abramsky~\cite[Conjecture~3.14]{KimAbramsky2023} conjectured that a set of Pauli observables whose measurement cover (its maximal commuting subsets) is contextual for some state is state-independently AvN in its partial closure, the abelian partial group generated by the observables. Khu, Tanggara, Jin and Bharti have since proved the conjecture~\cite{KhuEtAl2026}, as part of a unification of several notions of contextuality for Pauli observables. For parity AvN proofs the present results make the closure step explicit. The cover of Kim and Abramsky consists of maximal commuting sets, which contain the contexts, so an AvN proof by Pauli operators makes the empirical model on the cover contextual; the context products $S_v$ lie in the partial closure; and Theorem~4(b) with Lemma~\ref{S:lem:S-pauli} shows that adjoining the single context $\{S_v\}_v$ already gives a KS proof, on the same space and with at most $n$ additional observables.
\end{sremark}

\section{Theorem 5: the three levels}\label{S:sec:trichotomy}

Recall $\Om(H)=\sup\langle\chi_\epsilon\rangle$ over all sign patterns with $\prod_v\epsilon_v=-1$, all realizations on all Hilbert spaces and all states, and $n-2\le\Om(H)\le n$: the lower bound is attained by $A_e=\id$ for all $e$ and $\epsilon$ with a single $-1$, the upper bound is trivial since $\|S_v\|=1$.

\begin{slemma}\label{S:lem:chordal}
$L(H)$ is chordal iff $H$ has no cycle of length $\ge4$ (parallel edges and triangles are allowed).
\end{slemma}

\begin{proof}
A cycle $v_1v_2\cdots v_kv_1$ of length $k\ge4$ in $H$ gives the edges $e_i=v_iv_{i+1}$, which in $L(H)$ are adjacent iff they share a vertex, i.e.\ iff they are consecutive; so they form an induced $k$-cycle in $L(H)$ and $L(H)$ is not chordal. Conversely, let $e_1,\dots,e_k$ ($k\ge4$) be an induced cycle of $L(H)$ and $w_i$ a common vertex of $e_i$ and $e_{i+1}$. If $w_i=w_j$ for $i\neq j$ then $e_i,e_{i+1},e_j,e_{j+1}$ all contain $w_i$, so $e_i$ is adjacent to $e_j$ or $e_{j+1}$ in $L(H)$ with one of them non-consecutive to $e_i$ (as $k\ge4$), contradicting inducedness. Hence the $w_i$ are distinct and $e_1,\dots,e_k$ form a cycle of length $k$ in $H$.
\end{proof}

\begin{stheorem}[Theorem 5]
For every arrangement $H$ with $n$ contexts exactly one of the following holds:
(i) every cycle of $H$ has length $\le3$ (no $C_4$ minor), and $\Om(H)=n-2$;
(ii) $H$ is outerplanar and has a cycle of length $\ge4$, and $n-4+2\sqrt2\le\Om(H)\le n\cos(\pi/n)$;
(iii) $H$ is planar but not outerplanar, and $\Om(H)=n$ is attained by some realization and state, but in every realization the states attaining $n$ (for any $\epsilon$) form a proper subspace;
(iv) $H$ is not planar, and some realization has $\chi_\epsilon=n\id$ for some $\epsilon$, i.e.\ is a KS proof.
In particular $\Om(H)=n-2$, $n-2<\Om(H)<n$ and $\Om(H)=n$ hold exactly on levels (i), (ii) and (iii)--(iv), respectively.
\end{stheorem}

\begin{proof}
The four graph conditions are mutually exclusive and exhaustive, since a non-outerplanar graph has a $K_4$ or $K_{2,3}$ minor and hence a cycle of length $\ge4$.

(iv) and the proper-subspace clause of (iii). A realization has $\langle\psi|\chi_\epsilon|\psi\rangle=n$ for all unit vectors $\psi$ iff $\epsilon_vS_v=\id$ for all $v$, i.e.\ iff it is a KS proof. By Arkhipov's theorem~\cite{Arkhipov2012}, a connected arrangement admits a KS proof in finite dimension iff it is not planar; Theorem~4.1 of Paddock, Russo, Silverthorne and Slofstra~\cite{Paddock2023} shows that a planar connected arrangement admits no KS proof in any dimension, including commuting-operator realizations. A disconnected arrangement is handled one component at a time: a KS proof of $H$ restricts to each component with context scalars whose total sign is $-1$, so some component carries a KS proof, and conversely a KS proof of a non-planar component extends by $\id$ (Lemma~\ref{S:lem:S-lift}(a)). Hence for planar $H$ no realization has $\chi_\epsilon=n\id$, so the eigenspace of $\chi_\epsilon$ for the eigenvalue $n$ is a proper subspace in every realization.

(iii) $\langle\psi|\chi_\epsilon|\psi\rangle=n$ iff $\epsilon_vS_v\psi=\psi$ for all $v$, i.e.\ iff $\psi$ is an AvN state; apply Theorems~1 and~3.

(i) and (ii). Suppose first that every cycle of $H$ has length $\le3$. By Lemma~\ref{S:lem:chordal} the compatibility graph $L(H)$ is chordal. Fix a realization and a state. For every clique $C$ of $L(H)$ the observables $A_e$, $e\in C$, pairwise commute, hence have a joint distribution $p_C$ in the given state, and these distributions are consistent on overlaps. The maximal cliques of a chordal graph can be arranged in a junction tree (they satisfy the running intersection property), and Vorob'ev's theorem~\cite{Vorobev1962} then gives a joint distribution on all of $E$ whose marginals are the $p_C$; its restriction to the contexts (vertex stars, which are cliques of $L(H)$) is a noncontextual model of all measured statistics. In particular $\langle\chi_\epsilon\rangle\le n-2$, so $\Om(H)=n-2$.

Suppose next that $H$ contains a cycle $C=v_1v_2\cdots v_kv_1$ with $k\ge4$ and edges $e_i=v_iv_{i+1}$. Take the $k$-cycle realization $(B_1,\dots,B_k)$ on a space $\mH_0$ with $[B_i,B_{i+1}]=0$ and a state $\varphi$ with $\sum_i\eta_i\langle\varphi|B_iB_{i+1}|\varphi\rangle=\Om(C_k)>k-2$ for some signs $\eta$ with $\prod_i\eta_i=-1$; the maximal values are~\cite{BraunsteinCaves1990,KCBS2008,Araujo2013}
\begin{equation}
\Om(C_k)=\begin{cases} k\cos(\pi/k), & k \text{ even},\\[2pt] \dfrac{3k\cos(\pi/k)-k}{1+\cos(\pi/k)}, & k\text{ odd},\end{cases}
\label{S:eq:ncycle}
\end{equation}
both $>k-2$ for $k\ge4$ (for $k=4$: $2\sqrt2$). Set $A_{e_i}=B_i$ and $A_e=\id$ for all other edges $e$ of $H$. This is a realization: at a cycle vertex the two cycle edges commute and all other edges carry $\id$. Then $S_{v_i}=B_iB_{i+1}$ for $v_i\in C$ and $S_v=\id$ for $v\notin C$; with $\epsilon_{v_i}=\eta_i$ and $\epsilon_v=+1$ off the cycle, $\prod_v\epsilon_v=-1$ and
\begin{equation}
\langle\varphi|\chi_\epsilon|\varphi\rangle=\Om(C_k)+(n-k)>n-2,
\end{equation}
so $\Om(H)>n-2$. The quantitative lower bound $\Om(H)\ge n-4+2\sqrt2$ is Corollary~\ref{S:cor:excess}: the cycle contracts to $C_4$, and the excess $2\sqrt2-2$ of CHSH lifts to $H$. If in addition $H$ is outerplanar, Theorem~\ref{S:thm:angle} gives $\Om(H)\le n\cos(\pi/n)$; note $n-4+2\sqrt2\le n\cos(\pi/n)$ for $n\ge4$, with equality at $n=4$, since $2n\sin^2(\pi/2n)$ decreases in $n$.
\end{proof}

\begin{sremark}
Level (i) is the special case of the criterion of Xu and Cabello~\cite{XuCabello2019}, who showed that a compatibility graph admits a contextual quantum realization iff it has an induced cycle of length $\ge4$, in which the compatibility graph is the line graph $L(H)$; the relevant cycles are those of $H$ (Lemma~\ref{S:lem:chordal}). The proof above only needs Vorob'ev's theorem for the necessity and the $n$-cycle violations for the sufficiency. The levels are cut out by forbidden minors: level~(i) is ``no $C_4$ minor'', levels (i)--(ii) are ``no $K_4$ or $K_{2,3}$ minor'' and levels (i)--(iii) are ``no $K_5$ or $K_{3,3}$ minor'' (Proposition~\ref{S:prop:graph}); the five forbidden minors carry CHSH, the GHZ argument, Peres' argument, the pentagram and the square, and the corresponding proofs lift along minors (Lemma~\ref{S:lem:S-lift}). For a $k$-cycle, (ii) gives $k-2<\Om(C_k)\le k\cos(\pi/k)$, with equality for even $k$ (Proposition~\ref{S:prop:tight}); for odd $k$ the true value is smaller, e.g.\ $\Om(C_5)\approx3.944<5\cos(\pi/5)\approx4.045$. The exact value of $\Om$ on outerplanar arrangements without a Hamiltonian cycle of even length is open; the examples of Proposition~\ref{S:prop:tight} and Table~\ref{S:tab:npa} suggest that it is always reached by chained-Bell observables along a closed walk, with repeated operators allowed.
\end{sremark}

\section{Theorem 6: rigidity of the $K_4$ atom}\label{S:sec:rigid}

Label the six edges of $K_4$ on the vertex set $\{0,1,2,3\}$ as $A=A_{01}$, $A'=A_{23}$, $B=A_{02}$, $B'=A_{13}$, $C=A_{03}$, $C'=A_{12}$, so that the three pairs of opposite (non-adjacent) edges are $(A,A')$, $(B,B')$, $(C,C')$. Two edges of $K_4$ share a vertex unless they are opposite, so in every realization all pairs of observables commute except possibly the three opposite pairs. The context products are
\begin{equation}
S_0=ABC,\qquad S_1=AB'C',\qquad S_2=A'BC',\qquad S_3=A'B'C ,
\end{equation}
each a product of commuting involutions. With $A=X_1$, $A'=Y_1$, $B=X_2$, $B'=Y_2$, $C=X_3$, $C'=Y_3$ this is the arrangement of Table~\ref{S:tab:K4}.

\begin{stheorem}[Theorem 6; for (a)--(c) cf.\ Ref.~\cite{Santos2022}]\label{S:thm:S-rigid}
Let $(A_e)$ be a realization of $K_4$ on a Hilbert space $\mH$ and $\psi$ a unit vector with $S_v\psi=\epsilon_v\psi$ for $v=0,\dots,3$ and $\epsilon_0\epsilon_1\epsilon_2\epsilon_3=-1$. Then:
\begin{enumerate}
\item[(a)] $\{A,A'\}\psi=\{B,B'\}\psi=\{C,C'\}\psi=0$, where $\{P,Q\}=PQ+QP$.
\item[(b)] The closed subspace $\mH_0=\ker\{A,A'\}\cap\ker\{B,B'\}\cap\ker\{C,C'\}$ contains $\psi$ and is invariant under all six observables. The restrictions of $\{\id,A,A',AA'\}$, $\{\id,B,B',BB'\}$, $\{\id,C,C',CC'\}$ to $\mH_0$ span three pairwise commuting unital copies of $M_2(\mathbb{C})$, which generate a faithful unital representation of $M_8(\mathbb{C})$ on $\mH_0$. Consequently $\mH_0\cong\mathbb{C}^2\otimes\mathbb{C}^2\otimes\mathbb{C}^2\otimes\mathcal{K}$ for a Hilbert space $\mathcal K\neq0$, and $\dim\mH\ge8$.
\item[(c)] In this decomposition there are unitaries $U_1,U_2,U_3$ of $\mathbb{C}^2$ and signs $\sigma_e=\pm1$ such that $(U_1\otimes U_2\otimes U_3\otimes\id)$ conjugates $A,A'$ to $\sigma X_1,\sigma'Y_1$ (with $\id$ on the other factors), and likewise $B,B'$ to $\pm X_2,\pm Y_2$ and $C,C'$ to $\pm X_3,\pm Y_3$; and $\psi=\ket{\mathrm{GHZ}'}\otimes\varphi$ with $\varphi\in\mathcal K$ a unit vector and $\ket{\mathrm{GHZ}'}$ the unique joint eigenvector of $XXX$, $XYY$, $YXY$, $YYX$ with the eigenvalues $\epsilon_v$ corrected by the signs $\sigma_e$; for $\sigma_e=+1$ and $\epsilon=(+,-,-,-)$ it is $\ket{\mathrm{GHZ}}=(\ket{000}+\ket{111})/\sqrt2$.
\item[(d)] (Dimension staircase.) For every realization of $K_4$ on $\mathbb C^d$ and every $\epsilon$ with $\prod_v\epsilon_v=-1$, $\lambda_{\max}(\chi_\epsilon)\le2$ if $d\le3$ and $\lambda_{\max}(\chi_\epsilon)\le2\sqrt2$ if $d\le7$; the values $2$, $2\sqrt2$ and $4$ are attained for every $d\ge1$, $d\ge4$ and $d\ge8$, respectively. More precisely, every finite-dimensional realization is an orthogonal direct sum of invariant blocks on which
\begin{equation}
\|\chi_\epsilon\|=2\sqrt{1+s_1s_2+s_2s_3+s_3s_1},\qquad s_j=\sin\phi_j\in[0,1],
\label{S:eq:normformula}
\end{equation}
where $\phi_j\in[0,\pi]$ is the Jordan angle of the $j$-th pair on that block ($s_j=0$ if the pair acts by scalars there).
\end{enumerate}
\end{stheorem}

\begin{proof}
(a) We use only within-context commutation. In $S_0S_3=ABC\cdot A'B'C$, the factor $C$ commutes with $A'$ and $B'$ (all three lie in context~3) and with $C$ itself, so $ABC\,A'B'C=AB\,A'B'\,C^2=AB\,A'B'$; then $B$ commutes with $A'$ (context~2), so $S_0S_3=AA'BB'$. In $S_1S_2=AB'C'\cdot A'BC'$, the factor $C'$ commutes with $A'$ and $B$ (context~2), so $AB'C'A'BC'=AB'A'B$; then $B'$ commutes with $A'$ (context~3), so $S_1S_2=AA'B'B$. Applying both to $\psi$,
\begin{equation}
AA'BB'\psi=\epsilon_0\epsilon_3\psi,\qquad AA'B'B\psi=\epsilon_1\epsilon_2\psi=-\epsilon_0\epsilon_3\psi .
\end{equation}
Adding, $AA'(BB'+B'B)\psi=0$, and since $AA'$ is invertible (a product of involutions), $\{B,B'\}\psi=0$. The labelling of $K_4$ is symmetric under the permutations of the three opposite pairs (they correspond to the three perfect matchings of $K_4$, permuted transitively by its automorphisms, which preserve the context structure), so $\{A,A'\}\psi=\{C,C'\}\psi=0$ as well.

(b) Let $K_B=\{B,B'\}$. Then $BK_B=B^2B'+BB'B=B'+BB'B$ and $K_BB=BB'B+B'B^2=BB'B+B'$, so $[B,K_B]=0$; likewise $[B',K_B]=0$. The other four observables commute with both $B$ and $B'$, hence with $K_B$. Therefore $\ker K_B$ is invariant under all six observables (if $K_Bx=0$ then $K_B(Ex)=EK_Bx=0$). The same holds for $K_A=\{A,A'\}$ and $K_C=\{C,C'\}$, so $\mH_0$, the intersection of the three kernels, is a closed invariant subspace, and $\psi\in\mH_0$ by (a).

On $\mH_0$ the restrictions $b=B|_{\mH_0}$, $b'=B'|_{\mH_0}$ are Hermitian involutions with $bb'=-b'b$. Then $\id,b,b',c:=-ibb'$ are Hermitian involutions satisfying the Pauli relations $bb'=ic$, $b'c=ib$, $cb=ib'$ and pairwise anticommutation. They are linearly independent: if $\alpha\id+\beta b+\gamma b'+\delta c=0$, then conjugating by $b$ (which fixes $\id,b$ and negates $b',c$) and adding gives $\alpha\id+\beta b=0$, hence $\alpha=\beta=0$ since $b\neq\pm\id$ (it anticommutes with $b'$ on $\mH_0\neq0$); similarly $\gamma=\delta=0$. So they span a four-dimensional unital $*$-subalgebra $\mathcal B\subseteq B(\mH_0)$ with the multiplication table of $M_2(\mathbb C)$, i.e.\ $\mathcal B\cong M_2(\mathbb C)$ (the Clifford algebra $Cl_2(\mathbb C)$). Likewise for $\mathcal A$ and $\mathcal C$. Elements of different pairs commute, so $\mathcal A,\mathcal B,\mathcal C$ commute pairwise, share the unit $\id_{\mH_0}$, and the map $M_2\otimes M_2\otimes M_2\to B(\mH_0)$, $x\otimes y\otimes z\mapsto xyz$, is a unital $*$-homomorphism. Its domain $M_8(\mathbb C)$ is simple, so the map is injective, and $\mH_0$ is a faithful unital $M_8$-module. Every unital $*$-representation of $M_8(\mathbb C)$ on a Hilbert space is unitarily equivalent to a multiple of the defining representation, $\mH_0\cong\mathbb C^8\otimes\mathcal K$ with the algebra acting on the first factor; $\mathcal K\neq0$ because $\psi\neq0$. Hence $\dim\mH\ge\dim\mH_0\ge8$.

(c) In $M_2(\mathbb C)$, two anticommuting Hermitian involutions are $\vec n\cdot\vec\sigma$ and $\vec n'\cdot\vec\sigma$ with $\vec n,\vec n'$ orthogonal unit vectors (a Hermitian involution other than $\pm\id$ is traceless, hence $\vec n\cdot\vec\sigma$ with $|\vec n|=1$; anticommutation is $\vec n\cdot\vec n'=0$; $\pm\id$ is excluded because it commutes with everything). An $SU(2)$ rotation takes $(\vec n,\vec n')$ to $(\pm\hat x,\pm\hat y)$, and the signs can be absorbed into $\sigma_e$. Doing this in each tensor factor gives the stated normal form, under which $\epsilon_vS_v\psi=\psi$ becomes: the $\mathbb C^8$ part of $\psi$ (more precisely, $\psi$ viewed in $\mathbb C^8\otimes\mathcal K$) is annihilated by $\id-\tilde\epsilon_0XXX$, $\id-\tilde\epsilon_1XYY$, $\id-\tilde\epsilon_2YXY$, $\id-\tilde\epsilon_3YYX$ (each tensored with $\id_{\mathcal K}$), where $\tilde\epsilon_v=\epsilon_v\prod_{e\ni v}\sigma_e$ still has product $-1$. These four commuting Pauli strings generate a stabilizer group of rank~3 (the fourth is minus the product of the other three), whose joint $+1$ eigenspace in $\mathbb C^8$ is one-dimensional, spanned by a GHZ-type state $\ket{\mathrm{GHZ}'}$. Hence $\psi\in\ket{\mathrm{GHZ}'}\otimes\mathcal K$, i.e.\ $\psi=\ket{\mathrm{GHZ}'}\otimes\varphi$.

(d) \emph{Reduction of the signs.} Replacing an observable by its negative is again a realization and multiplies $\epsilon$ at both ends of its edge by $-1$; since every two vertices of $K_4$ are joined by an edge, these flips act transitively on the eight sign vectors with $\prod_v\epsilon_v=-1$. A flip does not change the Jordan angles defined below (it replaces $\phi_j$ by $\pi-\phi_j$), so we may take $\epsilon=(+,-,-,-)$ and $\chi:=\chi_\epsilon=ABC-AB'C'-A'BC'-A'B'C$, Mermin's operator.

\emph{Square of $\chi$.} Write $P=BC-B'C'$ and $R=BC'+B'C$, so $\chi=AP-A'R$; $A,A'$ commute with $P,R$. Using $A^2=A'^2=\id$, $\chi^2=P^2+R^2-AA'PR-A'ARP$. Direct expansion with the commutation relations gives $P^2+R^2=4\id-[B,B'][C,C']$, $PR=[B,B']+[C,C']$ and $RP=-[B,B']-[C,C']$, hence
\begin{equation}
\chi^2=4\,\id-[A,A'][B,B']-[B,B'][C,C']-[C,C'][A,A'],
\label{S:eq:chisq}
\end{equation}
the three-party analogue of Landau's identity $\mathcal B^2=4\id-[A,A'][B,B']$ for the CHSH operator~\cite{Landau1987}.

\emph{Block decomposition.} Two Hermitian involutions $A,A'$ generate a $*$-algebra whose irreducible representations have dimension $1$ (where $A,A'\in\{\pm1\}$) or $2$, where up to unitary equivalence $A=Z$ and $A'=\cos\phi\,Z+\sin\phi\,X$ with $0<\phi<\pi$ (Jordan's lemma~\cite{Jordan1875}). In finite dimension, decompose $\mathbb C^d$ under the algebra $\mathcal A$ of the first pair: $\mathbb C^d=\bigoplus_i V_i\otimes\mathcal M_i$ with irreducible $V_i$ of dimension $1$ or $2$, and the second and third pairs act on the multiplicity spaces $\mathcal M_i$, because they commute with $\mathcal A$. Decomposing each $\mathcal M_i$ under the second pair and then under the third pair in the same way shows that $\mathbb C^d$ is an orthogonal direct sum of invariant blocks $V^{(1)}\otimes V^{(2)}\otimes V^{(3)}$ on which pair $j$ acts irreducibly on the factor $V^{(j)}$ and trivially on the others. A block has dimension $2^k$, where $k$ is the number of pairs acting two-dimensionally on it.

\emph{Norm on a block.} On a two-dimensional factor, $AA'=\cos\phi_1\,\id+i\sin\phi_1\,Y$, so $[A,A']=2is_1J_1$ with $s_1=\sin\phi_1$ and $J_1=Y$; on a one-dimensional factor $[A,A']=0$, $s_1=0$, and we put $J_1=\id$. Likewise for the other pairs. The $J_j$ act on different tensor factors, so they commute, and Eq.~\eqref{S:eq:chisq} becomes
\begin{equation}
\chi^2=4\,\id+4\,(s_1s_2J_1J_2+s_2s_3J_2J_3+s_3s_1J_3J_1).
\end{equation}
The commuting involutions $J_1,J_2,J_3$ have a joint eigenvector with all eigenvalues $+1$ on every block (on a two-dimensional factor $Y$ has both eigenvalues), and $s_j\ge0$, so $\|\chi^2\|=4(1+s_1s_2+s_2s_3+s_3s_1)$ and, $\chi$ being Hermitian, Eq.~\eqref{S:eq:normformula} follows.

\emph{Staircase.} On $\mathbb C^d$ every block has dimension $2^k\le d$. If $d\le7$, then $k\le2$ on every block, so some $s_j=0$ and $\|\chi\|\le2\sqrt{1+1}=2\sqrt2$ there; if $d\le3$, then $k\le1$, two of the $s_j$ vanish and $\|\chi\|\le2$. Since $\lambda_{\max}(\chi)\le\|\chi\|$ on each block, the upper bounds follow. Attainment: on $\mathbb C^1$, all observables $+\id$ and $\epsilon=(+,+,+,-)$ give the noncontextual value $2$; on $\mathbb C^4=\mathbb C^2\otimes\mathbb C^2$, $A=A'=\id$, $(B,B')=(Z\otimes\id,X\otimes\id)$, $(C,C')=(\id\otimes Z,\id\otimes X)$ give $\chi=BC-B'C'-BC'-B'C=Z\otimes Z-X\otimes X-Z\otimes X-X\otimes Z$, a CHSH operator with $\chi^2=4\,\id+4\,Y\otimes Y$ and $\lambda_{\max}(\chi)=2\sqrt2$; on $\mathbb C^8$ the GHZ realization gives $4$. Adding a direct summand (for instance $\id$ on a complement) keeps a realization and does not lower $\lambda_{\max}$, so each value persists in all larger dimensions.
\end{proof}

\begin{sremark}\label{S:rem:rigid}
(i) (Relation to known self-tests.) Parts (a)--(c) are a self-test of the GHZ state in a single system: the tensor product structure is not assumed but derived from the commutation pattern of $K_4$, and the ``junk'' factor $\mathcal K$ and local unitaries are the usual freedoms of self-testing. This self-test is known. Since $L(K_4)$ is the octahedron $K_{2,2,2}$, a realization of $K_4$ is exactly a family of three pairs of Hermitian involutions in which observables of different pairs commute. These are the commutation assumptions of Santos, Jebarathinam and Augusiak~\cite{Santos2022}, whose three-qubit noncontextuality inequality $\langle A_1B_2B_3\rangle+\langle B_1A_2B_3\rangle+\langle B_1B_2A_3\rangle-\langle A_1A_2A_3\rangle\le2$ is $\langle\chi_\epsilon\rangle\le2$ for $\epsilon=(-,+,+,+)$ with $(A,A')=(A_1,B_1)$, $(B,B')=(A_2,B_2)$, $(C,C')=(A_3,B_3)$; from its maximal value $4$ they derive the anticommutation on the state, an invariant subspace isomorphic to $(\mathbb C^2)^{\otimes3}$, and the GHZ-type state and Pauli observables, together with robust versions and an $n$-qubit generalization. The proof above is a short alternative for the exact case: it uses no Jordan decomposition, and it applies verbatim to commuting-operator realizations on any Hilbert space. The same object is a commuting-operator strategy for the tripartite Mermin scenario with two observables per party, and Kaniewski~\cite{Kaniewski2016} gives robust self-testing bounds for Mermin's inequality in the tensor-product setting.

(ii) (Pentagram.) Let $(A_e)$ be a KS proof on $K_5$, i.e.\ any operator solution of Mermin's pentagram, Pauli or not. Deleting one context $\ast$ leaves, by Theorem~4(a), a realization of $K_4$ on the same space in which every joint eigenvector of the observables of $\ast$ is an AvN state; by (b) the space has dimension at least~$8$, and on $\mH_0$ the realization is the standard three-qubit one up to local unitaries, signs and a multiplicity (the observables of $\ast$ are products of $K_4$ observables up to sign, hence also standard there). This also follows from the rigidity of the magic pentagram game, which self-tests three EPR pairs~\cite{KalevMiller2017,ColadangeloStark2017}, through the correspondence of Cleve and Mittal between operator solutions and perfect strategies~\cite{CleveMittal2014}.

(iii) (Even dimension.) Every parity KS proof in finite dimension $d$ has $d$ even: taking determinants, $\prod_v\det S_v=\prod_e(\det A_e)^2=1$, while $\prod_v\det(\epsilon_v\id)=(\prod_v\epsilon_v)^d=(-1)^d$.

(iv) (Dimension witnesses.) Dimension-dependent bounds on noncontextuality witnesses go back to G\"uhne \emph{et al.}~\cite{Guhne2014}: commuting observables on a qubit never violate the KCBS and Peres--Mermin inequalities, on a qutrit the Peres--Mermin witness is at most $4(\sqrt5-1)\approx4.94$, and the witness of an even cycle $C_n$ is at most $1+\Om(C_{n-1})$ on a qutrit and reaches $n\cos(\pi/n)$ only in dimension at least four. Part (d) is the analogous staircase for the GHZ witness, with jumps at $d=4$ and $d=8$. The plateau $2\sqrt2$ is the single-system counterpart of the bound $2\sqrt2$ on Mermin's operator for biseparable three-qubit states~\cite{SeevinckUffink2002}.

(v) (Comparison with the exclusivity graph.) In the CSW framework (Sec.~\ref{S:sec:prism}) the $K_4$ witness has $16$ events, four per context, and its exclusivity graph is isomorphic to the complement of the Shrikhande graph (checked by the script), with $\alpha=3$ and $\vartheta=\alpha^*=4$. This is the graph $G_3$ that Liu \emph{et al.}~\cite{Liu2023} derive from Mermin's tripartite inequality; they reach $\vartheta=4$ with $16$ projectors spanning a seven-dimensional space and test it on a seven-dimensional photonic system. In the present normalization the CSW sum is $(\langle\chi_\epsilon\rangle+4)/2$, so their realization corresponds to the value $4$ in dimension $7$, whereas by (d) every realization of $K_4$ on $\mathbb C^7$ gives at most $2\sqrt2$, a CSW sum of $2+\sqrt2\approx3.41$. There is no contradiction: their events are projectors constrained only by the orthogonality of exclusive events, while here they are joint spectral projections of six $\pm1$ observables with the compatibility structure of $K_4$. Dimension thresholds are properties of the compatibility structure, not of the exclusivity graph.

(vi) (Smallest dimensions.) No arrangement has an AvN proof in dimension $d\le2$: for $d=1$ all observables are scalars, and for $d=2$ commuting non-scalar Hermitian involutions are $\pm$ each other, so the observables of each context are functions of a single observable and every state has a noncontextual model reproducing all context statistics~\cite{Kochen1967,Bell1966}, whereas an AvN state has none. By (b), an AvN proof on $K_4$ needs dimension $8$, and by Proposition~\ref{S:prop:K23dim} below, an AvN proof on $K_{2,3}$ needs dimension $4$; both bounds are attained (Tables~\ref{S:tab:K4} and~\ref{S:tab:K23}). We do not know whether some larger arrangement has an AvN proof in dimension $3$.

(vii) The script checks (a)--(b) numerically on a disguised realization (the three-qubit GHZ realization conjugated by a random product unitary and tensored with a random $3$-dimensional junk factor): the three anticommutators annihilate $\psi$ and $\dim\mH_0=24=8\cdot3$; it checks Eq.~\eqref{S:eq:normformula} on random irreducible blocks and the attaining realizations of (d).
\end{sremark}

\begin{sproposition}[Minimal dimension of the $K_{2,3}$ atom]\label{S:prop:K23dim}
$K_{2,3}$ has no AvN proof on $\mathbb C^3$. Hence the smallest dimension of an AvN proof on $K_{2,3}$ is $4$.
\end{sproposition}

\begin{proof}
Call the edges at the two vertices of degree three $a_1,a_2,a_3$ (context $P$) and $b_1,b_2,b_3$ (context $Q$), so that the vertices of degree two are the contexts $R_j=\{a_j,b_j\}$. Suppose that $\psi$ is an AvN state of a realization on $\mathbb C^3$. Replacing $b_j$ by $\epsilon_{R_j}b_j$ gives a realization with $\epsilon_{R_j}=+1$ and the same total sign, so we may assume that $a_jb_j\psi=\psi$, i.e.,
\begin{equation}
b_j\psi=a_j\psi\quad(j=1,2,3),\qquad a_1a_2a_3\psi=\epsilon_P\psi,\qquad b_1b_2b_3\psi=\epsilon_Q\psi,\qquad\epsilon_P\epsilon_Q=-1.
\label{S:eq:K23avn}
\end{equation}
The roles of $P$ and $Q$ and the indices $j$ may be permuted freely.

\emph{No observable is a scalar.} If $a_3=s\id$ with $s=\pm1$, then $b_3\psi=s\psi$, hence $a_1a_2\psi=s\epsilon_P\psi$ and, since $b_3$ commutes with $b_1,b_2$, $b_1b_2\psi=s\epsilon_Q\psi$. Then the contexts $\{a_1,a_2\}$, $\{b_1,b_2\}$, $\{a_1,b_1\}$, $\{a_2,b_2\}$ form an AvN proof of the $4$-cycle with total sign $(s\epsilon_P)(s\epsilon_Q)=-1$, which Theorem~\ref{S:thm:S1} excludes because $C_4$ is outerplanar.

\emph{No two observables of a context of degree three are equal up to sign.} If $a_1=\sigma a_2$ with $\sigma=\pm1$, then $a_1a_2a_3=\sigma a_3$, so $b_3\psi=a_3\psi=\sigma\epsilon_P\psi$ and $b_1b_2\psi=\sigma\epsilon_P\epsilon_Q\psi=-\sigma\psi$. But $b_1\psi=a_1\psi=\sigma a_2\psi=\sigma b_2\psi$, so $b_1b_2\psi=b_2b_1\psi=\sigma\psi$, a contradiction.

\emph{Structure on $\mathbb C^3$.} A non-scalar Hermitian involution on $\mathbb C^3$ has the form $s(\id-2|u\rangle\langle u|)$ with $s=\pm1$ and a unit vector $u$ spanning its one-dimensional eigenspace, and two such operators commute iff their vectors are parallel or orthogonal. Write $a_j=s_j(\id-2|u_j\rangle\langle u_j|)$ and $b_j=t_j(\id-2|w_j\rangle\langle w_j|)$. By the two previous steps $u_1,u_2,u_3$ are pairwise orthogonal, hence an orthonormal basis, and so are $w_1,w_2,w_3$. Then $a_1a_2a_3=-s_1s_2s_3\id$ and $b_1b_2b_3=-t_1t_2t_3\id$, so $\epsilon_P\epsilon_Q=-1$ becomes $\prod_js_jt_j=-1$. For each $j$ the vectors $u_j,w_j$ are parallel or orthogonal, and $b_j\psi=a_j\psi$ reads $t_j(\psi-2\langle w_j,\psi\rangle w_j)=s_j(\psi-2\langle u_j,\psi\rangle u_j)$. If $s_jt_j=-1$, this gives $\psi=\langle u_j,\psi\rangle u_j+\langle w_j,\psi\rangle w_j$; for parallel $u_j,w_j$ it would give $\psi=2\langle u_j,\psi\rangle u_j$ and hence $\psi=0$, so $u_j\perp w_j$ and $\psi\in\operatorname{span}(u_j,w_j)$. If $s_jt_j=+1$, it gives $\langle w_j,\psi\rangle w_j=\langle u_j,\psi\rangle u_j$, so either $u_j\parallel w_j$, or $u_j\perp w_j$ and $\psi\perp u_j,w_j$. The set $J=\{j:s_jt_j=-1\}$ has odd size.

\emph{$|J|=3$.} Write $\psi=\sum_kc_ku_k$. For each $j$, $\psi-c_ju_j$ lies in $\operatorname{span}(u_j,w_j)\cap u_j^\perp=\mathbb Cw_j$. As the $w_j$ are orthogonal, $0=\langle\psi-c_1u_1,\psi-c_2u_2\rangle=|c_3|^2$, and likewise $c_1=c_2=0$, so $\psi=0$.

\emph{$|J|=1$}, say $J=\{1\}$. Then $u_1\perp w_1$ and $\psi\in\operatorname{span}(u_1,w_1)$; let $x$ be a unit vector orthogonal to $u_1$ and $w_1$. If $u_2\perp w_2$ and $u_3\perp w_3$, then $\psi\perp u_2,u_3$ and $\psi\perp w_2,w_3$, so $\psi$ is parallel to both $u_1$ and $w_1$, which are orthogonal, and $\psi=0$. Otherwise, say $u_2\parallel w_2$. This vector is orthogonal to $u_1$ and to $w_1$, hence parallel to $x$. Then $u_3\perp u_1,x$ gives $u_3\parallel w_1$, and $w_3\perp w_1,x$ gives $w_3\parallel u_1$, so $u_3\perp w_3$ and therefore $\psi\perp u_3,w_3$, i.e.\ $\psi\perp u_1,w_1$; with $\psi\in\operatorname{span}(u_1,w_1)$ this gives $\psi=0$.

In every case $\psi=0$, a contradiction. Dimensions $1$ and $2$ are excluded by Remark~\ref{S:rem:rigid}(vi), and dimension $4$ is attained by Table~\ref{S:tab:K23}.
\end{proof}

The proposition also follows from the qutrit bound of G\"uhne \emph{et al.}~\cite{Guhne2014}: since $K_{2,3}$ is $K_{3,3}$ minus a vertex, an AvN proof of $K_{2,3}$ on $\mathbb C^3$ would lift (Lemma~\ref{S:lem:S-lift}) to a realization of $K_{3,3}$ on $\mathbb C^3$ in which the Peres--Mermin witness takes the value $6$, whereas their case analysis, which allows observables proportional to the identity, bounds it by $4(\sqrt5-1)<6$ on a qutrit. The steps of the proof above follow the same pattern (scalar observables, equal pairs, and contexts whose product is a scalar).

\section{Between the levels: the prism}\label{S:sec:prism}

The triangular prism $C_3\times K_2$ has vertices $0,1,2$ (top triangle), $3,4,5$ (bottom triangle) and the rungs $03,14,25$; it is a planar cubic graph on six vertices and nine edges, like $K_{3,3}$. It contains a subdivision of $K_{2,3}$ (for instance with branch vertices $0$ and $4$ and the three internally disjoint paths $0\!-\!1\!-\!4$, $0\!-\!3\!-\!4$, $0\!-\!2\!-\!5\!-\!4$), so it is not outerplanar (Proposition~\ref{S:prop:graph}) and, being planar, admits an AvN proof but no KS proof. Lifting the $K_{2,3}$ atom along this subdivision (Lemma~\ref{S:lem:S-lift}) gives a two-qubit AvN proof in which the edges $12$ and $35$ carry $\id$. Table~\ref{S:tab:prism} gives instead a three-qubit AvN proof with nine distinct non-identity Pauli observables, found by exhaustive search over assignments of three-qubit Pauli strings with $\ket{\mathrm{GHZ}}$ as the AvN state.

\begin{table}[t]
\caption{A three-qubit AvN proof of the prism with nine distinct non-identity Pauli observables. Edge $uv$ carries the listed observable; the context at vertex $v$ is the set of observables on its three edges. Context products: $S_0=Z_1Z_2$, $S_1=\id$, $S_2=-Y_1Y_2X_3$, $S_3=X_1Y_2Y_3$, $S_4=Z_2Z_3$, $S_5=\id$; their product is $-\id$; $\ket{\mathrm{GHZ}}$ has eigenvalues $(+,+,+,-,+,+)$.}
\label{S:tab:prism}
\begin{ruledtabular}
\begin{tabular}{llllll}
edge & observable & edge & observable & edge & observable\\
\colrule
$01$ & $Z_1$ & $34$ & $X_1$ & $03$ & $Z_2X_3$\\
$12$ & $Z_1Z_2$ & $45$ & $X_1Z_3$ & $14$ & $Z_2$\\
$02$ & $X_3$ & $35$ & $X_2Z_3$ & $25$ & $X_1X_2$\\
\end{tabular}
\end{ruledtabular}
\end{table}

Commutation within contexts is immediate from the table (e.g.\ at vertex~3 the observables $X_1$, $X_2Z_3$, $Z_2X_3$ pairwise commute, the last two anticommuting on qubits~2 and~3). With $\epsilon=(+,+,+,-,+,+)$ the witness $\chi_\epsilon$ has spectrum $\{6,2^{(\times6)},-2\}$: the top eigenvalue is simple, so $\ket{\mathrm{GHZ}}$ is the unique maximally violating state of this realization. The prism is thus a six-context, nine-observable arrangement that reaches the algebraic maximum $6$ on exactly one state of this realization, whereas the Peres--Mermin realization of the square reaches it on every state. More generally, the prism is planar, so it has no KS proof in any dimension (Theorem~5(iv) and its proof), and in every realization of the prism the value $6$ is reached only on a proper subspace. (The prism also contains a subdivision of $K_4$, e.g.\ on the branch vertices $0,1,2,3$ with the path $1\!-\!4\!-\!3$ and $2\!-\!5\!-\!3$ replacing two edges, so a GHZ-lifted proof exists as well; Theorem~6 applies to that sub-proof only when the subdivision edges carry the repeated operators of Lemma~\ref{S:lem:S-lift}(b).)

\emph{Exclusivity graphs.} In the framework of Cabello, Severini and Winter~\cite{CSW2014}, a witness $\chi_\epsilon=\sum_v\epsilon_vS_v$ with $\pm1$ observables is a sum of event probabilities: $\epsilon_vS_v=2\Pi_v-\id$ with $\Pi_v$ the spectral projection onto the joint outcomes of context $v$ whose product equals $\epsilon_v$, so $\chi_\epsilon=2\sum_v\Pi_v-n\id$. Expanding $\Pi_v$ into its $2^{d_v-1}$ joint-outcome projections ($d_v$ the degree of $v$) gives $\sum_v2^{d_v-1}$ events, and two events are \emph{exclusive} iff they belong to the same context or assign different values to a shared observable. Let $G_\epsilon(H)$ be the resulting exclusivity graph and $\alpha$, $\vartheta$, $\alpha^*$ its independence number, Lov\'asz number~\cite{Lovasz1979} and fractional packing number (the maximum of $\sum_iw_i$ over $w\ge0$ with $\sum_{i\in C}w_i\le1$ for every clique $C$). The CSW bounds read: noncontextual models give $\langle\chi_\epsilon\rangle\le2\alpha-n$, quantum theory gives $\le2\vartheta-n$, and theories obeying the exclusivity principle on this graph alone give $\le2\alpha^*-n$~\cite{CSW2014}.

\begin{sproposition}[prism versus square]\label{S:prop:csw}
Let $G_{\mathrm{prism}}$ and $G_{\mathrm{square}}$ be the exclusivity graphs of the witnesses of the prism and of $K_{3,3}$, for any $\epsilon$ with $\prod_v\epsilon_v=-1$.
\begin{enumerate}
\item[(a)] Both have $24$ vertices, are $9$-regular and have clique number $4$.
\item[(b)] Both have $(\alpha,\vartheta,\alpha^*)=(5,6,6)$, hence the bounds $(4,6,6)$.
\item[(c)] They are not isomorphic: $G_{\mathrm{prism}}$ has $112$ triangles and $G_{\mathrm{square}}$ has $96$.
\item[(d)] The square has a KS proof (the Peres--Mermin square), which attains $6$ in every state; the prism has none in any dimension, and in each of its realizations the value $6$ is attained only on a proper subspace.
\end{enumerate}
\end{sproposition}

\begin{proof}
(a) Both arrangements are simple cubic graphs with six contexts, so there are $6\cdot4=24$ events, and an event of a context is determined by the values of any two of its three observables. An event has $3$ exclusive partners in its own context and, for each of its $3$ observables, the $2$ events of the other context containing that observable that give it the opposite value: degree $9$. Events of non-adjacent contexts are never exclusive. Let $Q$ be a clique. If $Q$ meets three contexts, they are pairwise adjacent, and two events of $Q$ in one of them would both disagree with the events of $Q$ in the other two on the two shared observables, hence agree on two observables and coincide; since neither arrangement contains $K_4$, $|Q|\le3$. If $Q$ meets exactly two adjacent contexts $u,v$ with shared observable $e$, all events of $Q$ in $u$ give $e$ the value opposite to that of the events of $Q$ in $v$; only two events of a context give $e$ a fixed value, so $|Q|\le4$. A context itself is a $4$-clique. So the clique number is $4$.

(b) An independent set holds at most one event per context, and its events agree on shared observables, so it extends to a $\pm1$ assignment $a$ of all observables meeting the parity target $\prod_{e\ni v}a_e=\epsilon_v$ at each context it touches. Six such events would give an assignment meeting all six targets, which is impossible since $\prod_v\prod_{e\ni v}a_e=1\neq\prod_v\epsilon_v$. Any assignment misses an odd number of targets, and flipping one observable toggles the targets at its two ends, so in the connected arrangement misses can be paired off along paths until exactly one remains; the five events of the met targets are independent. Hence $\alpha=5$. The six context cliques partition the $24$ vertices, so $\alpha^*\le6$; the weight $1/4$ on every event is feasible because cliques have at most $4$ vertices, so $\alpha^*=6$. Finally $\alpha\le\vartheta\le\alpha^*$~\cite{CSW2014}, and the joint spectral projections of a quantum realization with an AvN state (Table~\ref{S:tab:prism}, resp.\ the Peres--Mermin square) are orthogonal for exclusive events and have total weight $\sum_v\langle\Pi_v\rangle=6$ in that state, so $\vartheta\ge6$.

(c) Triangles inside contexts: $6\binom43=24$. Triangles with two events in a context $u$ and one in an adjacent context $v$, sharing the observable $e$: the two events of $u$ must give $e$ the same value $x$ (one pair for each $x$) and the event of $v$ the value $-x$ (two choices), so there are $2\cdot1\cdot2=4$ such triangles for each ordered pair $(u,v)$, i.e.\ $8$ for each of the $9$ observables and $72$ in all. Triangles with one event in each of three contexts require an arrangement triangle: there are $4$ choices for the event in the first context, then $2$ in the second (the shared value is fixed), and the event in the third is fixed by its two shared values, so $8$ per arrangement triangle. The prism has the two triangles $\{0,1,2\}$ and $\{3,4,5\}$, while $K_{3,3}$ has none. Hence $24+72+16=112$ versus $24+72=96$.

(d) The Peres--Mermin square is a KS proof. The prism is planar, so it has no KS proof in any dimension~\cite{Arkhipov2012,Paddock2023}, and a realization in which every state attains $6$ would be one.
\end{proof}

Thus the triple $(\alpha,\vartheta,\alpha^*)$ of the exclusivity graph does not separate a state-independent parity witness from a state-dependent one, although for this pair the graphs themselves differ (already in their triangle counts); the planarity of the arrangement graph decides. This complements the observation of Cabello, Kleinmann and Budroni~\cite{CabelloKleinmannBudroni2015} that a set of tests whose graph admits state-independent contextuality need not reveal it: their point concerns one graph with different realizations, while Proposition~\ref{S:prop:csw} compares two different graphs that agree on the CSW triple. The script computes $\alpha$ exactly, $\alpha^*$ by linear programming and $\vartheta$ by semidefinite programming, and confirms (a)--(c), as well as the independence of $(\alpha,\alpha^*)$ from $\epsilon$ for the prism.

\section{Computations}\label{S:sec:computations}

All computations are performed by the script described in Sec.~\ref{S:sec:script}; Pauli computations use dense matrices with entries in $\{0,\pm1,\pm i\}$, for which floating-point products are exact, and are compared by exact equality.

\paragraph{Exhaustive classification of small graphs.} For each of the $1253$ graphs with at most seven vertices (all isomorphism classes, including disconnected graphs and isolated vertices) the script evaluates the three characterizations of outerplanarity of Proposition~\ref{S:prop:graph}---planarity of the cone, existence of a one-page book order (obtained from the rotation around the apex, Lemma~\ref{S:lem:rotation}, and verified combinatorially), and absence of a $K_4$ or $K_{2,3}$ subdivision (found by exhaustive path enumeration)---and finds them in agreement on every graph. For every outerplanar graph it verifies Theorem~\ref{S:thm:S1} on a random two-qubit Pauli realization (exactly) and on a random non-Pauli realization in dimension four. For every non-outerplanar graph it constructs the explicit Pauli AvN proof of Theorem~3 from a subdivision found in the graph and verifies Eq.~(1), context commutation, and $\prod_vS_v=-\id$. Table~\ref{S:tab:counts} lists the numbers of graphs in the four levels of Theorem~5.

\begin{table}[t]
\caption{Numbers of graphs with $n$ vertices (all isomorphism classes) in the four levels of Theorem~5: (i) every cycle of length $\le3$, $\Om=n-2$; (ii) outerplanar with a cycle of length $\ge4$; (iii) planar and not outerplanar; (iv) non-planar.}
\label{S:tab:counts}
\begin{ruledtabular}
\begin{tabular}{crrrrr}
$n$ & total & (i) & (ii) & (iii) & (iv)\\
\colrule
4 & 11 & 8 & 2 & 1 & 0\\
5 & 34 & 17 & 8 & 8 & 1\\
6 & 156 & 40 & 40 & 62 & 14\\
7 & 1044 & 96 & 181 & 545 & 222\\
\end{tabular}
\end{ruledtabular}
\end{table}

The entries for $n=4$ and $n=5$ can be read off by hand: on four vertices, $C_4$ and the diamond $K_4-e$ are the two graphs of level (ii) and $K_4$ the only graph of level (iii); on five vertices $K_5$ is the only non-planar graph.

\paragraph{Random tests of Theorem 1.} On $120$ random outerplanar multigraphs (random one-page book embeddings with random parallel edges, $3$--$8$ vertices) the identity (3) holds exactly for random Pauli realizations on $1$--$3$ qubits, sampled edge by edge uniformly among the Pauli strings commuting with the already assigned adjacent edges, and holds to $10^{-8}$ for random non-Pauli realizations in dimensions $2$--$6$, sampled edge by edge as the sign of a random Hermitian element of the commutant of the already assigned adjacent edges. In $71$ of the $120$ non-Pauli instances some pair of non-adjacent edges fails to commute, so the test is not vacuous; and a random vertex order gives a non-identity product in $32$ of $113$ instances (Remark~\ref{S:rem:order}).

\paragraph{Minimal qubit numbers.} The script enumerates, by backtracking, all assignments of $m$-qubit Pauli strings to the edges of $K_4$ and of $K_{2,3}$ that commute within contexts, and tests for each whether the context products pairwise commute and multiply to $-\id$ (by Lemma~\ref{S:lem:S-pauli} this characterizes Pauli AvN proofs; the signs of the edge operators are irrelevant). Results: $K_4$ has no Pauli AvN proof on one or two qubits, whether or not repeated strings and the identity string are allowed; $K_{2,3}$ has none on one qubit and $720$ string assignments on two qubits, all with six distinct non-identity strings (the $720=6!$ assignments form one orbit under the symmetries of the arrangement and of the two-qubit Pauli group). By Theorem~4(a),(b) and Lemma~\ref{S:lem:S-pauli} the first result is equivalent to the statement that the Mermin pentagram has no realization by two-qubit Pauli operators, even with repeated or trivial entries. (Both statements also follow from Theorem~\ref{S:thm:S-rigid}(b) and Remark~\ref{S:rem:rigid}(ii), which exclude AvN proofs of $K_4$ and KS proofs of $K_5$ in every dimension below eight; the search is an independent check.)

\paragraph{Angle bound.} On $60$ random outerplanar multigraphs with random non-Pauli realizations, the largest eigenvalue of $\chi_\epsilon$ over all admissible $\epsilon$ never exceeds $n\cos(\pi/n)$. The unitary chain lemma is tested on $3000$ random chains of unitaries in dimensions $2$--$4$ for each $n\in\{3,\dots,6\}$, with the last unitary chosen to enforce $Q_1\cdots Q_n=-\id$; random chains come close to the bound only for $n=3$. An adversarial search maximizes the left side of Eq.~\eqref{S:eq:chain} over the unitaries (BFGS with four random starts, $n\in\{3,4,5,7\}$, $d\in\{1,2,3\}$): it reaches $n\cos(\pi/n)$ for every $n$ and never exceeds it by more than $10^{-15}$ (rounding). The chained-Bell realization of Proposition~\ref{S:prop:tight}(a) attains $n\cos(\pi/n)$ exactly on $C_4$, the diamond, $C_6$, the domino ($C_6$ with a chord) and random triangulated $4$-, $6$-, $8$- and $10$-gons, and the folded realization of Proposition~\ref{S:prop:tight}(c) gives $1+3\sqrt3$.

\paragraph{Moment-matrix bounds.} For a few small arrangements the script computes an upper bound on $\Om(H)$ valid in every dimension by a moment-matrix (NPA-type) semidefinite program: rows and columns are indexed by the elements of $W(H)$ of length at most a given level, the entry for $(g,h)$ is a real variable depending only on the group element $g^{-1}h$ up to inversion (normalized to $1$ for $g=h$), and the matrix is positive semidefinite. A realization $\pi$ and a state $\psi$ give the feasible point $\operatorname{Re}\langle\psi|\pi(g^{-1}h)|\psi\rangle$ (the real part of a positive semidefinite moment matrix is positive semidefinite, and the witness is real), so the optimum bounds $\Om(H)$ in every dimension. The results are in Table~\ref{S:tab:npa}. They are numerical (floating-point interior-point solutions, not certified), so for the fan and for two squares at a vertex the equality of the upper bound with the explicit value is numerical evidence, not a proof; all other values in the table are proved (Lemma~\ref{S:lem:chordal} with Theorem~5(i), Proposition~\ref{S:prop:tight}).

\begin{table}[t]
\caption{Moment-matrix upper bounds on $\Om(H)$ for small outerplanar arrangements, at the stated level, compared with the noncontextual bound $n-2$, the bound $n\cos(\pi/n)$ of Theorem~2, and the best known value. The last column is proved except for the fan and two squares at a vertex, where an explicit realization meets the numerical upper bound.}
\label{S:tab:npa}
\begin{ruledtabular}
\begin{tabular}{lccccl}
arrangement & $n$ & level & moment-matrix bound & $n\cos(\pi/n)$ & $\Om(H)$\\
\colrule
triangle & 3 & 2 & 1.000 & 1.500 & 1\\
two triangles at a cut vertex & 5 & 2 & 3.000 & 4.045 & 3\\
$C_4$ & 4 & 2 & 2.828 & 2.828 & $2\sqrt2$\\
diamond ($C_4$ with a chord) & 4 & 2 & 2.828 & 2.828 & $2\sqrt2$\\
$C_5$ & 5 & 2 & 3.944 & 4.045 & 3.944~\cite{Araujo2013}\\
fan $F_5$ ($C_5$ with chords $02$, $03$) & 5 & 2;\ 3 & 4.045;\ 3.944 & 4.045 & 3.944 (numerical)\\
$C_6$ & 6 & 2 & 5.196 & 5.196 & $3\sqrt3$\\
domino ($C_6$ with chord $03$) & 6 & 2 & 5.196 & 5.196 & $3\sqrt3$\\
two squares at a cut vertex & 7 & 2 & 6.196 & 6.307 & $1+3\sqrt3$ (numerical)\\
\end{tabular}
\end{ruledtabular}
\end{table}

\paragraph{Lifting along minors.} Starting from the Pauli AvN proofs of $K_4$ (GHZ), of $K_{2,3}$ (cluster form) and of the prism, the script applies $200$ random chains of one to six lifting steps of Lemma~\ref{S:lem:S-lift} ($207$ subdivisions, $130$ added edges, $266$ vertex splits and $96$ added isolated vertices in total). Every chain ends with a valid realization of a non-outerplanar arrangement in which the original state is still an AvN state, and the excess $\langle\chi_\epsilon\rangle-(n-2)$ of a random state changes by at most $2\times10^{-15}$. Lifting CHSH from $C_4$ along minors gives exactly $n-4+2\sqrt2$ on random triangulated $n$-gons, $n=5,\dots,8$.

\paragraph{Word problem.} On $298$ random outerplanar multigraphs ($3$--$9$ vertices, random parallel edges) the word $s_{v_1}\cdots s_{v_n}$ in book order, and in a rotated book order, with the letters of each context in random order, reduces to the empty word in $W(H)$ by Tits' cancellation; for $K_4$ and $K_{2,3}$ the product is nontrivial in $W(H)$ in all $24$ and $120$ vertex orders, and the Pauli realization maps it to $-\id$ in each (Corollary~\ref{S:cor:racg}).

\paragraph{Rigidity, the staircase and the prism.} The script checks Theorem~6(a),(b) on the three-qubit GHZ realization conjugated by a random product unitary and tensored with a random three-dimensional factor (the anticommutators annihilate $\psi$ to $10^{-15}$ and $\dim\mH_0=24$). For Theorem~\ref{S:thm:S-rigid}(d) it checks Eq.~\eqref{S:eq:chisq} and Eq.~\eqref{S:eq:normformula} on $300$ random irreducible eight-dimensional blocks (largest deviations $5\times10^{-15}$ and $4.4\times10^{-15}$), checks that all eight odd sign vectors give the same top eigenvalue, that $200$ random blocks with at most two two-dimensional pairs stay below $2\sqrt2$ (resp.\ $2$), and that the explicit realizations reach $2$, $2\sqrt2$ and $4$ in dimensions $1$, $4$ and $8$. (The upper bounds for $d\le7$ rest on the block decomposition of the proof, which the script does not re-derive.) It verifies Table~\ref{S:tab:prism} exactly (context commutation, products, GHZ eigenvalues, spectrum); verifies both forms of the $K_{2,3}$ atom, the local Clifford map between them and its action on the singlet, and that a Hadamard gate on qubit~2 alone does not map the contexts; and, for the exclusivity graphs of the prism and the square, computes $\alpha$ exactly, $\alpha^*$ by linear programming, $\vartheta$ by semidefinite programming (\texttt{cvxpy}, CLARABEL solver), the clique numbers, the triangle counts, and an isomorphism test (Proposition~\ref{S:prop:csw}); for the $K_4$ witness it confirms that the exclusivity graph is isomorphic to the complement of the Shrikhande graph, with $(\alpha,\vartheta,\alpha^*)=(3,4,4)$.

\paragraph{Qutrit realizations of $K_{2,3}$.} On $\mathbb C^3$ a non-scalar Hermitian involution is $s(\id-2|x\rangle\langle x|)$, and two of them commute iff their vectors are parallel or orthogonal; after absorbing the signs $s$ into $\epsilon$, every realization is described by a \emph{type} (which observables are scalars and, for every pair of non-scalar observables sharing a context, whether their vectors are parallel or orthogonal) together with vectors satisfying the corresponding orthogonality relations. The script enumerates all $534$ consistent types of $K_{2,3}$ (types that would make a vector orthogonal to itself or need four mutually orthogonal vectors are discarded), imposes the orthogonality relations exactly as equality constraints, maximizes the witness from random starts (SLSQP), and evaluates $\max_\epsilon\lambda_{\max}(\chi_\epsilon)$ for the resulting observables. As a check of the method, the same search returns the known qutrit maxima of the cycles: $2$ for $C_4$ (no violation), $4\sqrt5-5\approx3.944$ for $C_5$ (KCBS) and $1+4\sqrt5-5\approx4.944$ for $C_6$~\cite{KCBS2008,Guhne2014}. For $K_{2,3}$ the largest value found is $3.000$, the noncontextual bound, far from the AvN value $5$ excluded by Proposition~\ref{S:prop:K23dim}. The search thus suggests that $K_{2,3}$ admits no contextuality at all on a qutrit; we have proved only the absence of AvN proofs.

\section{The verification script}\label{S:sec:script}

The ancillary file \texttt{verify\_outerplanar\_avn.py} (Python~3, \texttt{numpy}, \texttt{scipy}, \texttt{networkx}; \texttt{cvxpy} for the Lov\'asz numbers and the moment-matrix bounds, which are skipped with a notice if it is not installed) runs in about six minutes on a laptop and prints \texttt{PASS}/\texttt{FAIL} for every check:
\begin{enumerate}
\item the two atoms (Tables~\ref{S:tab:K4} and~\ref{S:tab:K23}): validity of the realizations, the context products, the operator identities $\prod_vS_v=-\id$, the joint eigenvectors and their eigenvalue patterns, and that neither atom is a KS proof;
\item cone duality: the stabilizer-apex constructions yield KS proofs on $K_5$ with the ten pentagram observables and, after deleting the two trivial edges, on $K_{3,3}$ with the nine Peres--Mermin observables; deleting any one context of either KS proof leaves an AvN proof; the direct-sum counterexample of Remark~\ref{S:rem:directsum};
\item Theorem~\ref{S:thm:S1} on random outerplanar multigraphs with random Pauli and random non-Pauli realizations, and the order dependence of Remark~\ref{S:rem:order};
\item the exhaustive classification of all $1253$ graphs with at most seven vertices (Table~\ref{S:tab:counts}), with Theorem~\ref{S:thm:S1} verified on each outerplanar graph and the explicit AvN proof of Theorem~3 verified on each non-outerplanar graph;
\item the exhaustive search for Pauli AvN proofs of $K_4$ and $K_{2,3}$ on one and two qubits;
\item the angle bound of Theorem~\ref{S:thm:angle} on random instances; the unitary chain lemma on random unitary chains and by adversarial search; the attainment of $n\cos(\pi/n)$ on even Hamiltonian outerplanar arrangements and the value $1+3\sqrt3$ for two squares at a vertex (Proposition~\ref{S:prop:tight}); the moment-matrix bounds of Table~\ref{S:tab:npa};
\item Theorem~\ref{S:thm:S-rigid}(a),(b) on a disguised GHZ realization, and Eqs.~\eqref{S:eq:chisq}, \eqref{S:eq:normformula} and the attaining realizations of Theorem~\ref{S:thm:S-rigid}(d);
\item Table~\ref{S:tab:prism};
\item the singlet and cluster forms of the $K_{2,3}$ atom and the local Clifford map between them; the exclusivity-graph invariants of Proposition~\ref{S:prop:csw} and of the $K_4$ witness;
\item lifting along minors (Lemma~\ref{S:lem:S-lift}, Corollary~\ref{S:cor:excess});
\item Theorem~\ref{S:thm:S1} as an identity in $W(H)$ and Corollary~\ref{S:cor:racg};
\item Proposition~\ref{S:prop:K23dim}: a search over all combinatorial types of realizations of $K_{2,3}$ on $\mathbb C^3$, with the known qutrit values of $C_4$, $C_5$ and $C_6$ as positive controls.
\end{enumerate}
The ancillary file \texttt{verify\_log.txt} contains the output of a full run. Section numbers in the script follow this list.

\end{document}